\documentclass[aps,physrev,reprint,amsmath,amssymb,floatfix]{revtex4-2}
\usepackage[T1]{fontenc}
\usepackage{graphicx,dsfont}
\usepackage{url}
\usepackage[hidelinks]{hyperref}
\graphicspath{{figures/}}

\makeatletter
\newcommand{\raggedcells}{\let\cat@arrayparboxrestore\@arrayparboxrestore
  \def\@arrayparboxrestore{\cat@arrayparboxrestore\raggedright\let\\\tabularnewline}}
\makeatother

\begin{document}
\title{CatHamIP: A Unified Machine Learning Interatomic Potential and Electronic Hamiltonian Model for Heterogeneous Catalysis}
\author{Taishiro Wakamiya}
\author{Atsushi Ishikawa}
\email[Contact author: ]{ishikawa.a.a8a2@m.isct.ac.jp}
\affiliation{Department of Transdisciplinary Science and Engineering, School of Environment and Society, Institute of Science Tokyo, Meguro-ku, Tokyo, Japan}

\begin{abstract}
We present CatHamIP, a single equivariant graph neural network for heterogeneous catalysis that predicts energy, forces, stress, and spin-polarized Kohn--Sham Hamiltonian matrices of multielement periodic systems in an atomic orbital basis.
We pretrained CatHamIP on energies, forces, and stresses from a large-scale density-functional theory (DFT) dataset and on spin-independent Hamiltonian matrices distilled from a general-purpose machine-learning Hamiltonian model, and fine-tuned it on spin-polarized DFT data, mainly for metal surfaces and adsorbates.
On surface test structures, CatHamIP predicted adsorption energies, band energies, and d-band centers with accuracy close to that of two standalone models trained separately, one on energy, forces, and stress only and the other on Hamiltonian matrices and magnetic moments.
It also reproduced the well-known correlation between the adsorption energy and the d-band center on metals and alloys.
For the H$_2$ dissociative adsorption on Cu(111), the activation energy relative to gas-phase H$_2$ and the clean surface agreed well with DFT calculations along the reaction path.
The occupation of the anti-bonding $\sigma^*$ orbital of H$_2$, obtained from the predicted Hamiltonian matrices, increased sharply before the transition state, as in DFT, capturing the weakening and cleavage of the H--H bond in terms of electronic structure.
In molecular dynamics of O on Co(0001), the d-band exchange splitting of O-bonded Co atoms correlated positively with the Co--O distance, again reproducing the DFT results.
CatHamIP enables electronic structure analysis to be integrated directly into geometry optimization, reaction path searches, and molecular dynamics simulations.
\end{abstract}
\maketitle

\section{Introduction}
\label{sec:intro}

Machine-learning interatomic potentials (MLIPs) learn energies and forces, and also stresses (together, EFS), from density-functional theory (DFT), enabling geometry optimization and molecular dynamics (MD) simulations at lower computational cost than DFT \cite{behler2007nnp,bartok2010gap,batatia2025macemp,unke2021mlff}.
General-purpose models that cover most elements of the periodic table are now publicly available \cite{chen2022m3gnet,deng2023chgnet,batatia2025macemp,batatia2025macemh1,wood2025uma}.
In catalysis, models trained on large datasets of surfaces and adsorbates have been used to predict adsorption energies and search for adsorption geometries \cite{chanussot2021oc20,lan2023adsorbml,allam2026aqcat25,wu2025clam}.

Beyond energetics and atomic structures, understanding catalytic activity and selectivity requires information on surface electronic structure.
On transition-metal surfaces, the d-band center has been widely used as a descriptor of adsorption strength \cite{hammer1995reactivity,hammer1996co,kitchin2004pt111,norskov2011dft}.
However, conventional MLIPs do not predict electronic structure, so obtaining a band structure or density of states (DOSs) requires a separate DFT calculation on the MLIP geometry.
Models that directly regress the DOSs or the d-band center from atomic structure provide only the learned quantities and those derived from them, not band structures or wavefunctions \cite{yeo2019dos,fung2022dos,lunger2024bandcenter}.

Previous studies have demonstrated that machine-learning models can directly predict Kohn--Sham Hamiltonian matrix elements in a localized basis from atomic structures \cite{schuett2019schnorb,li2022deeph,gong2023deephe3,zhong2023hamgnn,qian2026maceh,kulik2022roadmap}.
Diagonalizing the predicted Hamiltonian matrix yields band structures and DOSs without a self-consistent field (SCF) procedure.
General-purpose models covering many elements have also been reported \cite{wang2024universaldeeph,zhong2026unihamgnn,kaniselvan2025helm}, whose targets are molecules, bulk crystals, two-dimensional materials, and twisted layered systems.
Applications to surfaces and interfaces include polar slabs and heterostructures \cite{zhong2026hamgnnlr} and junctions with metal electrodes \cite{liu2026hamgnnnegf}.
For adsorption, machine-learning prediction of reactivity incorporating d-band theory \cite{wang2021tinnet} and first-principles construction of Newns--Anderson Hamiltonians for adsorbates \cite{hertl2026newns} have been reported.

To treat both the geometry and the electronic structure of catalyst surfaces, one could combine an MLIP for EFS and a machine-learning Hamiltonian model for electronic structure.
With two separate models, however, the DFT settings of the geometry and electronic-structure calculations should be consistent.
Thus, for example, one cannot use an electronic-structure model trained with a meta-generalized gradient approximation (meta-GGA) functional for geometries from a model trained with a GGA functional.

Unified models, in which a single neural network predicts energies, forces, and Hamiltonian matrix elements, have been reported for molecules \cite{schuett2019schnorb} and two-dimensional materials \cite{choi2025uniph}.
Energies and forces have also been obtained from predicted Hamiltonian matrices for molecules \cite{kim2026qhflow2}.
Machine-learning Hamiltonian models that account for spin have been reported for magnetic crystals and magnetic superstructures \cite{li2023magnetic,yu2026uhamgnn}.
However, jointly learning EFS and spin-polarized Hamiltonian matrices on surface-adsorbate systems has not been sufficiently explored.

\begin{figure*}[t]
\includegraphics[width=\textwidth]{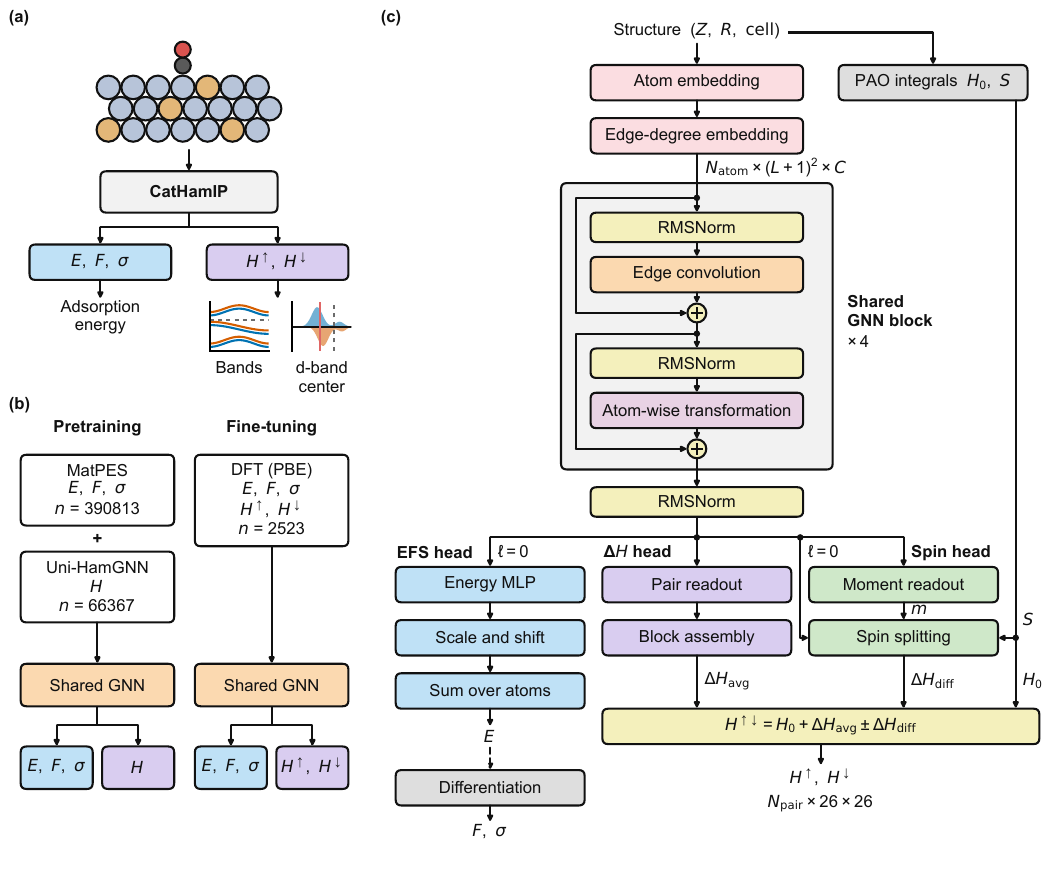}
\caption{Overview of CatHamIP.
(a) From the atomic configuration (atomic numbers $Z$, coordinates $R$, and lattice), a single model predicts energy $E$, forces $F$, stress $\sigma$, and the spin-polarized Hamiltonian matrices $H^{\uparrow}$ and $H^{\downarrow}$.
Adsorption energies are obtained from $E$, and band structures and d-band centers from $H^{\uparrow}$ and $H^{\downarrow}$ together with the overlap matrix $S$.
(b) Two-stage training procedure.
Pretraining jointly uses $E$, $F$, and $\sigma$ from MatPES and the Hamiltonian matrix $H$ predicted by Uni-HamGNN; the model learns the difference $\Delta H$ from $H_0$.
$H_0$ is the component of the Hamiltonian matrix that can be directly calculated from the atomic structure without self-consistent field (SCF) iterations.
Fine-tuning adds a spin output head and trains all parameters on spin-polarized DFT data.
$n$ is the number of training structures; in fine-tuning, $\sigma$ labels are available only for bulk structures (800 of 2523).
(c) Model architecture (MLP, multi-layer perceptron; RMSNorm, root-mean-square normalization; PAO, pseudoatomic orbital).
$\Delta H_\mathrm{avg}$ is the spin-averaged correction, $\Delta H_\mathrm{diff}$ is half the spin difference, and $m$ denotes magnetic moments.
Symbols beside the arrows denote array shapes (see Sec.~S3 for more details~\cite{SM}).}
\label{fig:1}
\end{figure*}

To address this gap, we developed CatHamIP, a model that uses a single shared graph neural network (GNN) to predict EFS and spin-polarized Hamiltonian matrices in a numerical atomic orbital basis, and applied it to surface-adsorbate systems (Fig.~\ref{fig:1}).
Because CatHamIP provides EFS and the Hamiltonian matrix from the same model at the same level of DFT, the electronic structure of each configuration obtained by geometry optimization, reaction path searches, or MD can be analyzed without additional DFT calculations.
During pretraining, we trained the model on EFS from the public bulk dataset MatPES \cite{kaplan2025matpes}.
For the Hamiltonian matrices, we distilled the predictions of the publicly available general-purpose machine-learning Hamiltonian model Uni-HamGNN, which served as the teacher \cite{zhong2026unihamgnn,hinton2015distilling}.
We then fine-tuned the model on spin-polarized DFT data for bulk systems, metal surfaces, and adsorbates.
We evaluated accuracy on a test set of surfaces absent from training and on external adsorption datasets, and we applied the model to the correlation between adsorption energy and the d-band center, the electronic structure along a reaction path, and the local electronic structure at finite temperature.

\section{Methods}
\label{sec:methods}

\subsection{Model architecture}
\label{sec:arch}

CatHamIP takes atomic numbers, atomic coordinates, and lattice vectors as input and predicts EFS together with the spin-polarized Kohn--Sham Hamiltonian matrices.
CatHamIP covers 77 elements.
The electronic Hamiltonian is represented in the OpenMX pseudoatomic orbital (PAO) basis, a type of numerical atomic orbital basis.
In this basis, the Kohn--Sham Hamiltonian is represented by a matrix $H$, and CatHamIP predicts its matrix elements.

The shared GNN adopts eSEN-type equivariant message passing with a maximum angular-momentum degree of 6, 64 feature channels, and a cutoff radius of 5~\AA{} \cite{fu2025esen,passaro2023escn}.
Its SO(2) convolutions apply the same weights to the $+m$ and $-m$ components without mixing them, which preserves reflection symmetry in planes containing the bond axis.
The atomic features obtained from four message-passing layers are shared by the EFS output head, the Hamiltonian output head, and the spin output head added during fine-tuning [Fig.~\ref{fig:1}(c)].

The EFS output head predicts the atomic energy $E_i$ from the rotationally invariant features of each atom.
The total energy, forces, and stress are obtained as
\[
E=\sum_i E_i,\qquad
\mathbf{F}_i=-\frac{\partial E}{\partial\mathbf{r}_i},\qquad
\boldsymbol{\sigma}=\frac{1}{V}\frac{\partial E}{\partial\boldsymbol{\varepsilon}},
\]
where $\mathbf{r}_i$ is the atomic position, $V$ is the cell volume, and $\boldsymbol{\varepsilon}$ is the strain tensor.
The derivatives are evaluated by automatic differentiation in PyTorch \cite{paszke2019pytorch}.

The Kohn--Sham Hamiltonian matrix is partitioned into a component $H_0$ that can be calculated directly from the atomic structure and a component $\Delta H$ determined by the SCF calculation:
\[
H=H_0+\Delta H.
\]
$H_0$ consists of the kinetic energy, the nonlocal pseudopotential, and the projector expansion of the neutral-atom potential \cite{ozaki2005projector}.
$H_0$ and the overlap matrix $S$ are obtained by numerical integration of the PAO basis and the pseudopotentials; thus, only $\Delta H$ is learned.

For each pair of atoms whose PAOs overlap, the Hamiltonian output head constructs orbital blocks from the atomic features using Clebsch--Gordan coefficients.
Averaging each intersite block with the transpose of the block for the reversed pair and symmetrizing the on-site blocks make the Hamiltonian matrix Hermitian.

The spin-polarized Hamiltonian matrices are constructed from the spin-averaged component $\Delta H_\mathrm{avg}$ and the spin-difference component $\Delta H_\mathrm{diff}$, which is half the difference between the two spins. The spin-up and spin-down components are obtained as
\begin{gather*}
H^\uparrow=H_0+\Delta H_\mathrm{avg}+\Delta H_\mathrm{diff},\\
H^\downarrow=H_0+\Delta H_\mathrm{avg}-\Delta H_\mathrm{diff}.
\end{gather*}
The magnetic moment of atom $i$ is defined as $m_i=g_i\mathds{1}[\gamma_i>0]$ from a signed value $g_i$ predicted by the spin output head and a logit $\gamma_i$ for the presence of a magnetic moment.
The spin output head constructs an effective exchange field $u_i$ for each orbital shell from the magnetic moment of atom $i$ and neighboring atoms (within 6~\AA{}, whose PAOs overlap with those of atom $i$).
The spin-difference component for orbital $\mu$ of atom $i$ and orbital $\nu$ of atom $j$ is
\[
\Delta H_{\mathrm{diff},ij}[\mu,\nu]=\frac{1}{2}\left(u_i^{s(\mu)}+u_j^{s(\nu)}\right)S_{ij}[\mu,\nu],
\]
where $s(\mu)$ denotes the shell to which orbital $\mu$ belongs.
Because the effective exchange field is linear in the magnetic moments, reversing the signs of all magnetic moments interchanges $H^\uparrow$ and $H^\downarrow$.
At inference, the only input is the atomic structure, and the magnetic moments are also predicted by the model.
Section~S3 of the Supplemental Material~\cite{SM} gives the detailed network configuration and hyperparameters.

\subsection{Training datasets}
\label{sec:data}

For the EFS labels in pretraining, we used version 2025.2 of the MatPES Perdew--Burke--Ernzerhof (PBE) dataset \cite{kaplan2025matpes}.
We split the dataset by parent material into 390813 training, 21175 validation, and 21201 test structures.
For the Hamiltonian matrix labels, we used the spin-independent components, without spin--orbit coupling, of the Hamiltonian matrices predicted by Uni-HamGNN 2.1 \cite{zhong2026unihamgnn,zhong2025unihamgnnweights} for a stratified sample of 66367 structures from the training set.
Subtracting $H_0$ calculated in the same basis from these predictions gave the $\Delta H$ labels.
We sampled 128 structures from the validation set in the same manner to validate $\Delta H$.

The fine-tuning dataset consists of adsorbed surfaces, clean surfaces, bulk structures, and gas-phase molecules.
The surface systems comprise surfaces of elemental metals and binary ordered alloys of Fe, Co, Ni, Cu, Ru, Rh, Pd, Ag, Ir, Pt, and Au.
Near-surface and skin alloy surfaces and Pt-based catalyst surfaces (Pt, Pt alloys, and Pt skin alloys) were also included \cite{shin2021ptskin}.
The 17 adsorbates are H, C, N, O, OH, CO, NO, N$_2$, H$_2$O, NH$_2$, NH$_3$, CH$_3$, CH$_4$, CHO, COOH, OOH, and C$_2$H$_4$.

For each adsorption site enumerated with the Atomic Simulation Environment (ASE) and the Alloy Catalysis Automated Toolkit (ACAT), we created three structures with different adsorbate heights \cite{hjorthlarsen2017ase,han2023acat}.
To avoid unphysical close contacts, we relaxed the structures for 30 steps with the fast inertial relaxation engine (FIRE) algorithm using the MatPES (PBE) task of the SevenNet-Omni model \cite{kim2026sevennetomni,bitzek2006fire}.
Structures of surface-adsorbate systems, except those of the Pt-based catalyst surfaces, were sampled by stratifying the surface, adsorbate, and adsorbate height; see Sec.~S2~\cite{SM} for details.
For the clean slabs, a 22~\AA{} vacuum gap was placed between slabs.

For bulk structures, we used 1000 structures sampled from MatPES by stratification, with one structure per parent material and at most 32 atoms.
We divided them into 800 training, 100 validation, and 100 test structures according to the pretraining split, so the parent materials of the bulk test structures were not in the training set of either stage.

The dataset comprises 3072 structures: 2056 surface systems, 1000 bulk structures, and 16 gas-phase molecules, of which 2523 were used for training, 279 for validation, and 270 for testing.
Surface systems were split so that predictions could be assessed for surfaces absent from training: all clean and adsorbed structures of the same surface were assigned to only one of the training, validation, and test sets.
For elemental metals and binary ordered alloys, structures with the same metal or compound, crystal phase, and Miller indices (parent surface) were treated as the same surface; for example, all structures of elemental Au(111) are in the test set.
For near-surface and skin alloys, each clean surface and its adsorbed structures were treated as one surface.
All Pt-based catalyst surfaces were used for training; see Sec.~S2~\cite{SM} for details.

\subsection{Training conditions}
\label{sec:training}

The model was trained in two stages: pretraining on EFS and Hamiltonian matrices, followed by fine-tuning on spin-polarized DFT data.

In fine-tuning, we added the spin output head to the pretrained model and trained all parameters, including the shared GNN.
For the energy, we used the total energy minus the sum of the isolated-atom energies.
The elemental energy references included corrections obtained by ridge regression on the training data and were kept fixed during training.
Stress was learned only for bulk structures.
Table~S3(b)~\cite{SM} lists the training conditions of both stages.
We used AdamW with AMSGrad \cite{loshchilov2019adamw,reddi2018amsgrad}.
In both stages, the weight decay was $10^{-5}$ and the learning rate decayed to 1\% of its maximum.
We used the model from the final epoch for evaluation.

To examine how joint learning and pretraining affect prediction accuracy, we constructed the following models for comparison: (1)~a standalone MLIP (predicting EFS only), (2)~a standalone Hamiltonian model (predicting only Hamiltonian matrices and magnetic moments), (3)~a unified model with EFS-only pretraining, and (4)~a unified model with no pretraining.
The standalone MLIP and the standalone Hamiltonian model were fine-tuned with only the loss of the corresponding quantities, starting from models pretrained on EFS alone and on $\Delta H$ alone, respectively.
Table~S4~\cite{SM} gives the validation errors after pretraining for the unified model and the models pretrained on EFS alone and on $\Delta H$ alone.
Section~S5~\cite{SM} gives the learning rates of the unified comparison models.

\subsection{Loss functions}
\label{sec:loss}

We used the Huber loss for EFS and the Hamiltonian matrix elements \cite{huber1964loss}:
\[
h_\delta(x)=
\begin{cases}
x^2/2, & |x|\le\delta,\\
\delta(|x|-\delta/2), & |x|>\delta.
\end{cases}
\]
The EFS loss is
\[
\begin{aligned}
L_\mathrm{EFS}={}&\left\langle 2h_{0.1}\!\left(\frac{E_s-\hat{E}_s}{N_s}\right)\right\rangle_s
+\left\langle 2h_{0.1}(F_{i\alpha}-\hat{F}_{i\alpha})\right\rangle_{i\alpha}\\
&+0.1\left\langle 2h_{0.1}(\sigma_{sk}-\hat{\sigma}_{sk})\right\rangle_{sk},
\end{aligned}
\]
where hatted variables are reference values, $N_s$ is the number of atoms in structure $s$, $\alpha$ is a force component, and $k$ is a stress component.
The errors in energy, forces, and stress are in eV/atom, eV/\AA{}, and GPa, respectively, and $\langle\cdot\rangle$ denotes the average over the corresponding labels.

In pretraining, we classified the Hamiltonian matrix elements as on-site, intersite with interatomic distances shorter than 3~\AA{}, and intersite with longer distances.
With the error relative to the teacher $e=\Delta H-\Delta\hat{H}$ and matrix elements in hartree (Ha), the loss for the Hamiltonian matrix elements is
\[
\begin{aligned}
L_{\Delta H}={}&0.5\left\langle h_{0.1}\!\left(\frac{e}{0.1\,\mathrm{Ha}}\right)\right\rangle_\mathrm{on}\\
&+0.125\left\langle h_{0.1}\!\left(\frac{e}{0.1\,\mathrm{Ha}}\right)\right\rangle_\mathrm{near}\\
&+0.375\left\langle h_{0.1}\!\left(\frac{e}{0.1\,\mathrm{Ha}}\right)\right\rangle_\mathrm{far}.
\end{aligned}
\]

The total pretraining loss is
\begin{gather*}
L_\mathrm{pretrain}=L_\mathrm{EFS}+\lambda_t L_{\Delta H},\\
\lambda_t=\frac{a_t^\mathrm{EFS}}{3a_t^{\Delta H}},\qquad
a_t^q=0.99a_{t-1}^q+0.01g_t^q,
\end{gather*}
where $g_t^q$ is the norm of the gradient of each loss with respect to the shared GNN and $a_t^q$ is its exponential moving average.
As in GradNorm, the loss weight was adjusted on the basis of gradient norms so that the moving averages of the contributions of the EFS and Hamiltonian matrix-element losses were in a 3:1 ratio \cite{chen2018gradnorm}.

The total fine-tuning loss is
\[
L_\mathrm{FT}=L_\mathrm{EFS}+w_H L_H+0.1L_m+0.1L_g+10^{-4}L_\mathrm{aux},
\]
\[
L_H=L_\mathrm{avg}^\mathrm{on}+L_\mathrm{avg}^\mathrm{off}+L_\mathrm{diff}^\mathrm{on}+L_\mathrm{diff}^\mathrm{off}.
\]
The loss for the spin-averaged component $L_\mathrm{avg}^\mathrm{on/off}$ was calculated after removing the component $c_sS$ corresponding to a difference in energy origin:
\[
L_\mathrm{avg}^\mathrm{on/off}=\left\langle h_{0.1}\!\left(\frac{\Delta H_\mathrm{avg}-\Delta\hat{H}_\mathrm{avg}-c_sS}{0.1\,\mathrm{Ha}}\right)\right\rangle_\mathrm{on/off},
\]
\[
c_s=\operatorname*{arg\,min}_c\left\|\Delta H_\mathrm{avg}-\Delta\hat{H}_\mathrm{avg}-cS\right\|_F^2,
\]
where $\|\cdot\|_F$ is the Frobenius norm.
$c_s$ was obtained from the whole matrix of each structure.
The spin-difference component $L_\mathrm{diff}^\mathrm{on/off}$ was learned on structures in which the maximum absolute atomic magnetic moment was higher than $0.1\,\mu_\mathrm{B}$.
With the signed DFT Mulliken magnetic moments $\hat{m}$ as input, we calculated
\[
L_\mathrm{diff}^\mathrm{on/off}=\left\langle h_{0.1}\!\left(\frac{\Delta H_\mathrm{diff}[\hat{m}]-\Delta\hat{H}_\mathrm{diff}}{0.01\,\mathrm{Ha}}\right)\right\rangle_\mathrm{on/off}.
\]
The weight $w_H$ of the Hamiltonian matrix-element loss was set to 27.8, targeting a 3:1 ratio of the gradient norms of the EFS and Hamiltonian matrix-element losses.
The magnetic moments are learned with two losses.
$L_m$ is a regression loss for the signed value $g_i$ and is applied only to atoms whose DFT magnetic moment exceeds $0.05\,\mu_\mathrm{B}$ in magnitude.
$L_g$ is a classification loss for the logit $\gamma_i$, which determines whether an atom has a magnetic moment at all, and is applied to all atoms.
They are
\begin{gather*}
L_m=\left\langle h_{0.1}(g_i-\hat{m}_i)\right\rangle_{|\hat{m}_i|>0.05\,\mu_\mathrm{B}},\\
L_g=\left\langle \mathrm{BCE}\!\left(\gamma_i,\mathds{1}\!\left[|\hat{m}_i|>0.05\,\mu_\mathrm{B}\right]\right)\right\rangle_i,
\end{gather*}
where BCE denotes the binary cross-entropy.

The auxiliary loss $L_\mathrm{aux}$ was introduced to improve the numerical stability of electronic structure calculations; it acts on the error of the Hamiltonian matrix along directions with small eigenvalues of the overlap matrix.
For a selected structure and wave vector $\mathbf{k}$, let $X$ be the matrix whose columns are the eigenvectors $v_j$ of $S(\mathbf{k})$ with eigenvalues $0<\lambda_j\le0.03$, scaled as $v_j/\sqrt{\max(\lambda_j,0.01)}$, and let $p$ be its number of columns.
Let $R_q(\mathbf{k})$ ($q=\mathrm{avg},\mathrm{diff}$) be the Bloch sum of the prediction error of the spin-averaged or spin-difference component after removing $c_{s,q}S$, where $c_{s,q}$ is obtained separately for each component in the same way as $c_s$.
With $R_q(\mathbf{k})$ expressed in eV, we defined
\begin{gather*}
r_q=\frac{\|X^\dagger R_q(\mathbf{k})X\|_F}{\sqrt{p}},\\
L_\mathrm{aux}=\left\langle\frac{1}{2}\left[h_{0.1\,\mathrm{eV}}(r_\mathrm{avg})+h_{0.1\,\mathrm{eV}}(r_\mathrm{diff})\right]\right\rangle.
\end{gather*}
Here, $r_q$ is the magnitude of the error $R_q(\mathbf{k})$ within the space spanned by the small-eigenvalue directions of $S(\mathbf{k})$, where errors in the Hamiltonian matrix are most strongly amplified in the eigenvalues.
The scaling by $1/\sqrt{\max(\lambda_j,0.01)}$ weights each direction by this amplification, and dividing by $\sqrt{p}$ normalizes for the number of such directions.
In $L_\mathrm{aux}$, the spin-difference component of all structures, including non-magnetic ones, was constructed from the model-predicted magnetic moments.
The average was taken at the $\Gamma$ point, and Sec.~S5~\cite{SM} gives the selected structures.

\subsection{DFT calculations}
\label{sec:dft}

The fine-tuning labels and the reference values for evaluating surface systems were calculated with OpenMX 4.0 using the PBE exchange--correlation functional and collinear spin polarization \cite{ozaki2026openmx,ozaki2003pao,ozaki2004basis,ozaki2005projector,perdew1996pbe}.
Hubbard $U$ corrections, spin--orbit coupling, and dispersion corrections were not used.

The PAO basis sets and pseudopotentials were taken from the 2019 OpenMX database \cite{ozaki2019vpspao}, with the element-wise settings matching those of Uni-HamGNN.
The real-space grid cutoff was 400~Ry, and the grid origin was set to $(0,0,0)$.
The $k$-point meshes were $\Gamma$-centered, and the number of divisions along each periodic direction was set to the smallest number for which the $k$-point spacing was at most 0.22~\AA$^{-1}$.
We used a single $k$-point along the surface normal of slabs and the $\Gamma$ point for gas-phase atoms and molecules.
The electronic temperature was 300~K, and the Kohn--Sham potential was mixed with the RMM-DIISV method.
The SCF convergence threshold for the change in the sum of band energies was set to $10^{-6}$~Ha.
The isolated-atom energies were calculated with 15~\AA{} cubic cells, and the lowest-energy solution among converged solutions from different initial magnetic moments was adopted.
Section~S1~\cite{SM} gives more details.

\subsection{Evaluation of adsorption energies and electronic structure}
\label{sec:eval}

The adsorption energy $E_\mathrm{ads}$ was calculated as
\[
E_\mathrm{ads}=E_\mathrm{slab+ads}-E_\mathrm{slab}-\sum_j\nu_jE_j^\mathrm{gas},
\]
where $E_\mathrm{slab+ads}$ and $E_\mathrm{slab}$ are the total energies of the adsorbed and clean surfaces, $E_j^\mathrm{gas}$ is the total energy of the gas-phase reference species, and $\nu_j$ is the stoichiometric coefficient.
For all datasets, $E_\mathrm{ads}$ was obtained from single-point calculations at fixed geometries.
For the external adsorption datasets FCC5-Ads and AlloyMix-Ads (Sec.~\ref{sec:external}), we used the geometries relaxed in the original datasets.
Section~S2~\cite{SM} gives the gas-phase reference species for the test set, FCC5-Ads, and AlloyMix-Ads, and Table~S7(a)~\cite{SM} gives those for the data of Andersen \textit{et~al.}~\cite{andersen2019beyond} (Sec.~\ref{sec:dband}).

The electronic structure was obtained by solving the generalized eigenvalue problem
\[
H^\eta(\mathbf{k})C^\eta(\mathbf{k})=S(\mathbf{k})C^\eta(\mathbf{k})\varepsilon^\eta(\mathbf{k})
\]
for each wave vector $\mathbf{k}$ and spin $\eta$ ($\uparrow$ or $\downarrow$), where $C^\eta(\mathbf{k})$ is the matrix of eigenvector coefficients and $\varepsilon^\eta(\mathbf{k})$ is the diagonal matrix of eigenvalues.
To prevent near-linear dependence of the PAO basis from amplifying the effect of small errors in the Hamiltonian matrix elements on the eigenvalues, we diagonalized the overlap matrix $S(\mathbf{k})$ and used a reduced basis that excludes directions with eigenvalues of 0.01 or smaller.
The same reduction was applied to both CatHamIP and the reference DFT.

Band energies were evaluated at the $\Gamma$ point and up to three other $k$ points taken at even intervals from the $k$ points of the DFT SCF calculation.
Levels within $\pm2$~eV of the reference DFT chemical potential obtained in the full basis were matched in order of energy.
For each structure, we subtracted from the predicted levels an energy-origin shift common to both spins, $c=\operatorname*{arg\,min}_c\sum_\eta\|H^\eta-\hat{H}^\eta-cS\|_F^2$, obtained in the same way as $c_s$ (Sec.~\ref{sec:loss}), and calculated the mean absolute error (MAE) weighted by the number of levels in both spin channels.
Because both spins share the same origin, errors in the relative position of the two spin channels are included in the MAE.
One bulk structure with no levels in this window was excluded.

The d-band center $\varepsilon_d$ was obtained as the energy centroid of the d-projected density of states (PDOS) $D_d(E)$,
\[
\varepsilon_d=\frac{\int(E-\mu_\mathrm{e})D_d(E)\,dE}{\int D_d(E)\,dE},
\]
where $\mu_\mathrm{e}$ is the electron chemical potential, determined for both DFT and CatHamIP so that the Fermi--Dirac occupations at an electronic temperature of 300~K give the number of valence electrons.
Orbital projections used the Mulliken scheme \cite{mulliken1955population}.
We evaluated the outermost-layer metal atoms for the test set and the metal atoms forming the adsorption site on the adsorbed surface for FCC5-Ads and AlloyMix-Ads.
For the test set, we also evaluated $\varepsilon_d$ of the top two layers and of all metal layers (Sec.~S5~\cite{SM}).
For $\varepsilon_d$ of the test set and the external datasets (Secs.~\ref{sec:ham} and \ref{sec:external}), we used the range from $-10$ to $+5$~eV relative to $\mu_\mathrm{e}$ and the same $k$ mesh as the DFT SCF calculations.
The exchange splitting was defined as $\varepsilon_{d\downarrow}-\varepsilon_{d\uparrow}$.
Table~S10~\cite{SM} summarizes the target atoms and settings of $\varepsilon_d$ in each figure and table.

For the correlation analysis with the data of Andersen \textit{et~al.}, we used the same gas-phase references as in the original work \cite{andersen2019beyond}.
Both the adsorbed and clean surfaces were fixed at the geometries relaxed in the original work \cite{andersen2019nomad}.
Following the definition in the original work, we calculated $\varepsilon_d$ with the tetrahedron method on a $14\times14$ $k$-point mesh ($14\times21$ for AB alloys), integrating up to the energy on the unoccupied side at which the PDOS divided by the atomic volume fell below 0.01~\AA$^{-3}$/eV.
We set the lower limit of the integration ($-10$~eV) and the atomic volume (Table~S10~\cite{SM}), which the original work does not specify, and averaged $\varepsilon_d$ over the metal atoms forming the adsorption site.

For each image along the reaction path of H$_2$ dissociative adsorption on Cu(111) (Sec.~\ref{sec:neb}), we obtained the electronic structure on a $5\times5\times1$ $k$-point mesh at an electronic temperature of 300~K.
The $\sigma$ and $\sigma^*$ occupations of H$_2$ were obtained by projection onto the in-phase and out-of-phase combinations of the first s radial functions of the two H atoms (Sec.~S8~\cite{SM} gives the definition).
The H s-orbital PDOS was the sum of the Mulliken projections onto all s orbitals of H, broadened with Gaussian functions of width 0.1~eV.
Sections~S6 and~S7~\cite{SM} give more details on the bulk property benchmarks and the external datasets, respectively.

\subsection{Reaction path calculations}
\label{sec:neb}

We obtained the reaction path for the H$_2$ dissociative adsorption on Cu(111) with CatHamIP as follows.
The Cu(111) slab was a $3\times3$ cell with four layers built from the CatHamIP bulk lattice constant (3.651~\AA{}), with the bottom two layers fixed and a vacuum of at least 20~\AA{}.
The initial state (IS) had H$_2$ placed parallel to the surface directly above a surface Cu atom, and the final state (FS) had one H atom each at the fcc and hcp sites adjacent to that Cu atom; both were relaxed until the maximum force was 0.001~eV/\AA{} or less.
We obtained the reaction path by the climbing-image nudged elastic band (NEB) method with 23 images and optimized it with FIRE with a force convergence threshold of 0.01~eV/\AA{} \cite{henkelman2000cineb,bitzek2006fire}.
The IS, transition state (TS), and FS were characterized as minima or a first-order saddle point by vibrational analysis, with the forces numerically differentiated using displacements of $\pm0.005$~\AA{} (Sec.~S8~\cite{SM}).
Energies are relative to the sum of the clean surface and gas-phase H$_2$.

\subsection{Molecular dynamics simulations}
\label{sec:md}

To examine the local electronic structure of O-covered Co(0001) at finite temperature, we performed molecular dynamics (MD) simulations in the NVT ensemble at 300~K with CatHamIP.
For this, we used a $3\times3$ cell with a four-layer slab built from the CatHamIP lattice constants of bulk hcp Co ($a = 2.504$~\AA{}, $c = 4.042$~\AA{}).
Using CatHamIP and the FIRE algorithm with a force convergence threshold of 0.02~eV/\AA{}, we relaxed the bulk (both atomic positions and lattice constants) and the slabs (with the bottom two layers fixed).
In the initial structure, an O atom was adsorbed on the hcp site, as this gave the lowest energy among the top, bridge, fcc, and hcp sites.
The O coverage is 1/9 monolayer (ML).

We ran the MD simulations with TorchSim \cite{cohen2025torchsim}.
Equilibration was done for 2~ps (0.5 fs time step) with a Langevin thermostat with a relaxation time of 100~fs.
We then ran 10~ps with a thermostat relaxation time of 1~ps.
For each of the clean and O-covered surfaces, we ran four trajectories with different initial velocities.
The outermost-layer Co atoms were classified by their distance from the O atom, including periodic images: Bonded (shorter than 2.3~\AA{}), Second (2.3~\AA{} or longer and shorter than 3.5~\AA{}), and Far (3.5~\AA{} or longer).

We extracted structures every 200~fs from each trajectory and calculated the electronic structure of 200 structures per system with CatHamIP.
The electronic structure calculations used a $6\times6\times1$ $k$-point mesh, an electronic temperature of 300~K, and a reduced basis with an eigenvalue threshold of 0.01.
The atom-resolved, spin-resolved $\varepsilon_d$ were obtained in the range from $-10$ to $+5$~eV relative to $\mu_\mathrm{e}$.
The PDOS was broadened with Gaussian functions with a width of 0.15~eV.

For the DFT validation, we used the relaxed 0 K structure of the O-covered surface and six and one structures extracted from the MD trajectories of the O-covered and clean surfaces, respectively; Section~S9~\cite{SM} gives the detailed results.

\section{Results and Discussion}
\label{sec:results}

\subsection{Accuracy of energy, force, and stress predictions}
\label{sec:efs}

To examine whether joint learning of the Hamiltonian matrix elements preserves the accuracy of the model as an interatomic potential, we evaluated EFS and adsorption energies $E_\mathrm{ads}$ on the test set.
The test set is the test split of the fine-tuning dataset (Sec.~\ref{sec:data}): 270 structures comprising 139 adsorbed surfaces, 31 clean surfaces, and 100 bulk structures.
$E_\mathrm{ads}$ was obtained at fixed structures partially relaxed after adsorbate placement (Sec.~\ref{sec:eval}).

\begin{figure*}[t]
\includegraphics[width=\textwidth]{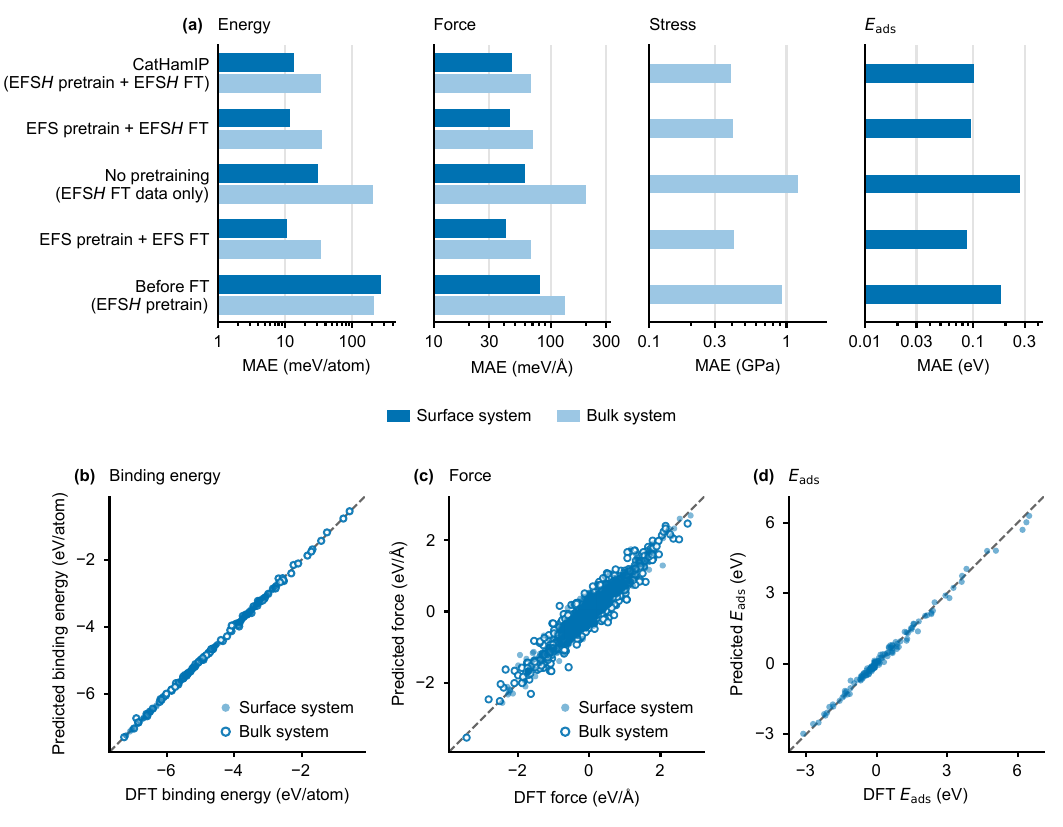}
\caption{Prediction of Energy, force, stress (EFS) and adsorption energy $E_\mathrm{ads}$ on the test set.
(a) EFS and $E_\mathrm{ads}$ MAEs for five models trained under different conditions.
Model names indicate the quantities learned during pretraining (pretrain) and fine-tuning (FT); EFS$H$ denotes joint learning of EFS and Hamiltonian matrix elements, and ``EFS pretrain + EFS FT'' is the standalone MLIP.
(b)--(d) Comparison of CatHamIP predictions with DFT.
(b) Binding energy of atoms (270 structures).
(c) Atomic force components (15609 surface and 4473 bulk).
(d) $E_\mathrm{ads}$ (139 reactions).}
\label{fig:2}
\end{figure*}

Figures~\ref{fig:2}(b) and \ref{fig:2}(c) compare the energies and forces of CatHamIP with DFT for the test set; for the surface systems, the energy and force MAEs of CatHamIP were 13.8 meV/atom and 46.6 meV/\AA{}, respectively, and the $E_\mathrm{ads}$ MAE for 139 reactions was 0.103 eV [Fig.~\ref{fig:2}(d) and Table~S5(a)~\cite{SM}].
The $E_\mathrm{ads}$ MAE was close to that of the standalone MLIP trained on EFS alone (0.088 eV), and the bulk energy, force, and stress MAEs were comparable (Table~S5(a) and Sec.~S6~\cite{SM}).
Joint learning of the Hamiltonian matrix elements thus retains accuracy close to that of the standalone MLIP for $E_\mathrm{ads}$ and bulk EFS.
For surface structures, the energy and force MAEs were larger than those of the standalone MLIP by 3.2 meV/atom and 4.9 meV/\AA{}, respectively.

We next examined how the training procedure affects EFS accuracy.
The unified model with no pretraining had an $E_\mathrm{ads}$ MAE of 0.270 eV and larger energy and force errors than CatHamIP for both surface and bulk structures [Fig.~\ref{fig:2}(a) and Table~S5(a)~\cite{SM}].
The unified model with EFS-only pretraining had an $E_\mathrm{ads}$ MAE of 0.096 eV, comparable to CatHamIP.
Thus, training procedures that include pretraining reduced the EFS and $E_\mathrm{ads}$ errors substantially relative to training on the fine-tuning data alone, and adding knowledge distillation of Hamiltonian matrices to pretraining did not substantially impair the prediction of $E_\mathrm{ads}$.

\subsection{Accuracy of electronic structure predictions}
\label{sec:ham}

To examine whether the unified model predicts Hamiltonian matrices accurately enough for electronic structure analysis of catalyst surfaces, we evaluated band energies, $\varepsilon_d$, and exchange splittings on the test set.
We obtained the electronic structure from the Hamiltonian matrix $H=H_0+\Delta H$ predicted by CatHamIP and the overlap matrix $S$, in the same reduced basis as the reference DFT (Sec.~\ref{sec:eval}).

\begin{figure*}[t]
\includegraphics[width=\textwidth]{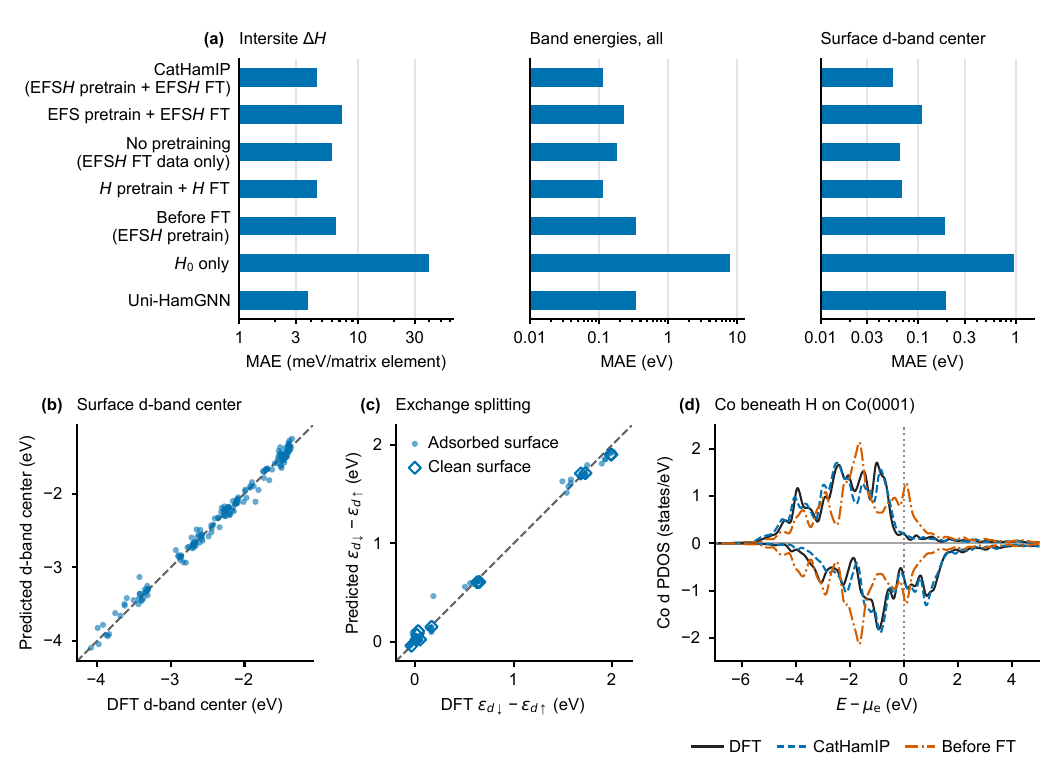}
\caption{Electronic structure predictions on the test set.
(a) MAEs for the intersite matrix elements of $\Delta H$, band energies, and d-band centers for CatHamIP and the comparison models.
Model names follow Fig.~\ref{fig:2}(a), and ``$H$ pretrain + $H$ FT'' is the standalone Hamiltonian model.
Band energy MAEs were evaluated for all 269 structures after aligning the energy origin of each structure with a shift common to both spins (Sec.~\ref{sec:eval}).
(b) CatHamIP and DFT d-band centers for outermost-layer metal atoms (170 structures).
(c) CatHamIP and DFT exchange splittings on magnetic surfaces (66 structures: 54 adsorbed and 12 clean surfaces).
(d) Spin-resolved d-orbital PDOS of the H-adsorbing Co atoms for the H-Co(0001) system (Co--H distance 1.51 \AA{}).
Spin-up and spin-down PDOS are plotted in the positive and negative directions.
Energies are relative to $\mu_\mathrm{e}$ (dotted line), with Gaussian broadening of width 0.1 eV.}
\label{fig:3}
\end{figure*}

The accuracy of the electronic-structure properties is summarized in Fig.~\ref{fig:3}.
For band energies within $\pm2$ eV of the DFT chemical potential, the MAE was 0.116 eV over all 269 structures [Fig.~\ref{fig:3}(a)], and the MAEs for surfaces and bulk systems were 0.083 and 0.347 eV, respectively; also see Table~S5(a)~\cite{SM}.
The $\varepsilon_d$ MAE for metal atoms in the outermost layer was 0.055 eV [Fig.~\ref{fig:3}(b)].
For 66 magnetic surface structures, the exchange splitting, defined as the difference between spin-down and spin-up d-band centers of metal atoms in the outermost layer, had an MAE of 0.0374 eV [Fig.~\ref{fig:3}(c)].
For example, for H adsorbed on Co(0001), Fig.~\ref{fig:3}(d) shows that CatHamIP reproduces the DFT spin-up and spin-down d-orbital PDOS of the Co atom nearest to H.
The model before fine-tuning, which has no spin-difference component $\Delta H_\mathrm{diff}$, gives identical PDOS for the two spins.

Compared with the standalone Hamiltonian model, CatHamIP gave a comparable band energy MAE and a smaller surface $\varepsilon_d$ MAE (Tables~S5(a) and S5(b)~\cite{SM}), so joint learning retains the accuracy of the Hamiltonian matrix.
In addition, CatHamIP has 42.3\% fewer parameters than the combination of standalone MLIP and Hamiltonian models (Table~S3(a)~\cite{SM}).
It should be emphasized that the learning of $\Delta H$ is required for quantitative electronic-structure predictions; we also obtained the electronic structure from $H_0$ alone, and it gave a band energy MAE of 7.79 eV over all 269 structures [Fig.~\ref{fig:3}(a)].
This indicates that learning $\Delta H$, which is determined by the SCF calculation, is essential for predicting electronic structure properties.

Compared with its pretraining teacher Uni-HamGNN, which was not trained on our DFT settings, CatHamIP gave smaller band energy and $\varepsilon_d$ MAEs [Fig.~\ref{fig:3}(a)].
Uni-HamGNN targets non-magnetic systems, and the spin-independent output without spin--orbit coupling that we used as the teacher always gives zero exchange splitting; its exchange-splitting MAE on magnetic surfaces was 0.773 eV.
In contrast, the teacher had a smaller MAE than CatHamIP for the intersite matrix elements of $\Delta H$ (3.77 vs 4.50 meV per matrix element; Fig.~\ref{fig:3}(a)), so accuracy for the matrix elements did not necessarily translate into accuracy for the electronic-structure property.

To evaluate the training procedure that includes knowledge distillation of Hamiltonian matrices, we compared CatHamIP with the unified model with EFS-only pretraining.
CatHamIP reduced the surface band energy MAE by approximately 30\% and $\varepsilon_d$ MAE by approximately 50\%, and it had smaller band energy errors on 216 of the 269 structures (Table~S5(a) and Fig.~S3~\cite{SM}).
When $\varepsilon_d$ was evaluated over the top two layers or over all metal layers, CatHamIP also had smaller MAEs than this model (Table~S5(c)~\cite{SM}).
Thus, the training procedure with knowledge distillation of Hamiltonian matrices improved the prediction accuracy of electronic structure.

The above results show that CatHamIP predicted both interatomic interactions and electronic structure with accuracy close to that of the corresponding standalone models.
This indicates that the features from the local atomic environment can be shared within a single neural network.
Moreover, by combining knowledge distillation from an existing general-purpose machine-learning Hamiltonian model with fine-tuning on spin-polarized DFT data, we extended the knowledge of a teacher model for non-magnetic systems to predicting the electronic structure of magnetic surfaces.
This training strategy could be an effective way to develop unified models for specific classes of materials from existing machine-learning models, without constructing new large-scale DFT datasets of Hamiltonian matrices.

\subsection{Accuracy of adsorption energies and d-band centers on external datasets}
\label{sec:external}

To examine the accuracy for adsorption structures not seen during training, we evaluated CatHamIP on two external adsorption datasets.
FCC5-Ads, used to validate SevenNet-Omni, comprises adsorption structures on the (100) and (111) surfaces of five fcc metals (120 reactions) \cite{kim2026sevennetomni,kim2025sevennetdata}, and AlloyMix-Ads consists predominantly of adsorption structures on alloy surfaces selected from AQCat25 (133 reactions, Sec.~S7~\cite{SM}) \cite{allam2026aqcat25}.
For both datasets, we held the geometries relaxed in the original datasets fixed and obtained $E_\mathrm{ads}$ from single-point calculations with our DFT and CatHamIP (Sec.~\ref{sec:eval}).

\begin{figure*}[tp]
\includegraphics[width=\textwidth]{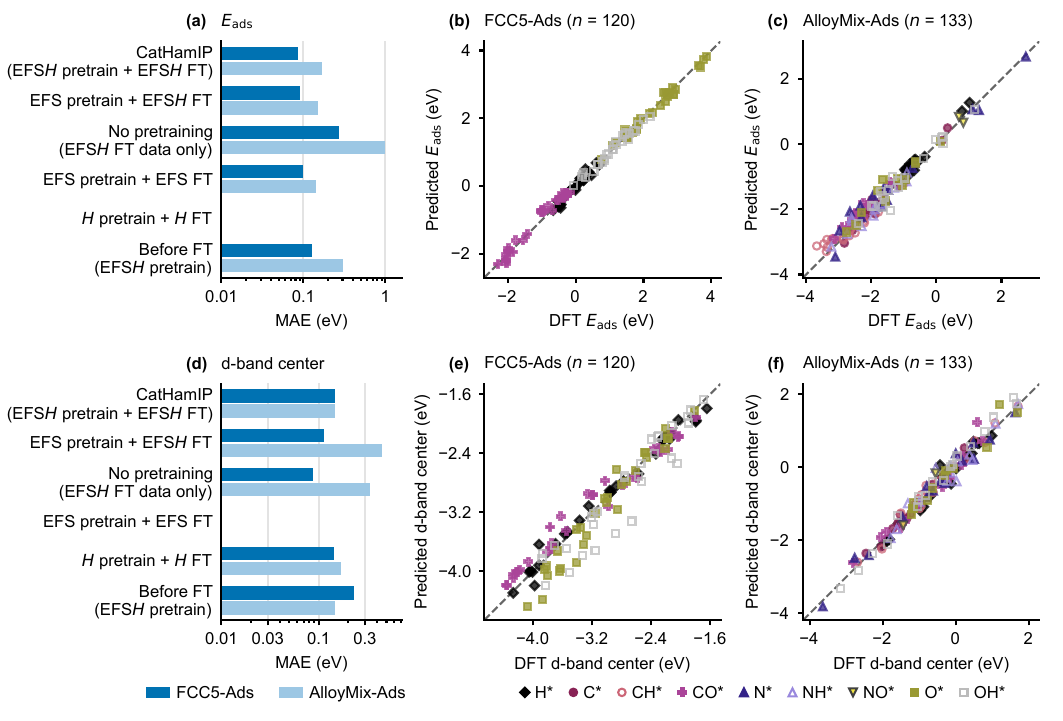}
\caption{Predictions of adsorption energies ($E_\mathrm{ads}$) and d-band centers ($\varepsilon_d$) on external datasets.
(a) $E_\mathrm{ads}$ MAEs and (d) $\varepsilon_d$ MAEs for CatHamIP and the comparison models.
Model names follow Figs.~\ref{fig:2}(a) and \ref{fig:3}(a); models without a bar do not predict that quantity.
(b), (e) FCC5-Ads (120 reactions on the (100) and (111) surfaces of Cu, Pd, Pt, Ag, and Au).
(c), (f) AlloyMix-Ads (133 reactions, predominantly on alloy surfaces).
DFT values were calculated in this work at the geometries relaxed in the original datasets.
(b), (c) $E_\mathrm{ads}$.
(e), (f) $\varepsilon_d$ of surface metal atoms forming the adsorption site.}
\label{fig:4}
\end{figure*}

The $E_\mathrm{ads}$ MAEs of CatHamIP were 0.086 eV for FCC5-Ads and 0.169 eV for AlloyMix-Ads [Figs.~\ref{fig:4}(a)--\ref{fig:4}(c) and Table~\ref{tab:2}].
These MAEs were close to those of the standalone MLIP (0.098 and 0.143 eV), whereas the unified model with no pretraining gave 0.270 and 0.985 eV.
In addition to $E_\mathrm{ads}$, we also evaluated the prediction of the local electronic structure at adsorption sites.
The $\varepsilon_d$ MAEs of metal atoms forming the adsorption site were 0.147 eV for FCC5-Ads and 0.147 eV for AlloyMix-Ads [Figs.~\ref{fig:4}(d)--\ref{fig:4}(f) and Table~\ref{tab:2}].
The unified model with EFS-only pretraining gave MAEs of 0.113 eV and 0.447 eV, respectively.
Compared with this model, CatHamIP had a larger MAE on FCC5-Ads but an MAE approximately one-third as large on the predominantly alloy dataset AlloyMix-Ads.
Like the unified model with EFS-only pretraining, the unified model with no pretraining had a smaller MAE than CatHamIP on FCC5-Ads (0.088 eV) and a larger MAE on AlloyMix-Ads (0.338 eV).
Therefore, the training procedure with knowledge distillation of Hamiltonian matrices substantially improved the prediction of $\varepsilon_d$ on the predominantly alloy dataset AlloyMix-Ads.

\begin{table*}[t]
\raggedcells
\caption{Prediction errors (MAEs) of CatHamIP and the comparison models on external datasets.
A dash indicates a quantity that a model does not predict, and where a row label lists two items separated by a slash, the entries give the corresponding values in the same order.
We obtained $E_\mathrm{ads}$ from single-point calculations at the fixed geometries relaxed in the original datasets.
The d-band center is that of the surface metal atoms forming the adsorption site.}
\label{tab:2}
\begin{ruledtabular}
\begin{tabular}{p{5.0cm}cccccc}
 & & EFS-only & No & Standalone & Standalone & Before \\
Metric & CatHamIP & pretraining & pretraining & MLIP & Hamiltonian model & fine-tuning \\
\colrule
$E_\mathrm{ads}$, FCC5-Ads/AlloyMix-Ads (eV, 120/133 reactions) & 0.086/0.169 & 0.092/0.151 & 0.270/0.985 & 0.098/0.143 & --- & 0.129/0.303 \\
d-band center, FCC5-Ads/AlloyMix-Ads (eV, 120/133 reactions) & 0.147/0.147 & 0.113/0.447 & 0.088/0.338 & --- & 0.143/0.172 & 0.230/0.148 \\
\end{tabular}
\end{ruledtabular}
\end{table*}

In catalytic materials search, it is important not only to select candidate materials on the basis of $E_\mathrm{ads}$ but also to understand how composition and local structure affect adsorption properties in terms of electronic structure.
In alloy catalysts in particular, the combinations of elements and their spatial arrangements create diverse local chemical environments.
The ability to simultaneously predict $E_\mathrm{ads}$ and electronic structure for elemental metal or alloy surfaces is therefore particularly useful.

\subsection{Relationship between the d-band center and adsorption energy}
\label{sec:dband}

\begin{figure*}[t]
\includegraphics[width=\textwidth]{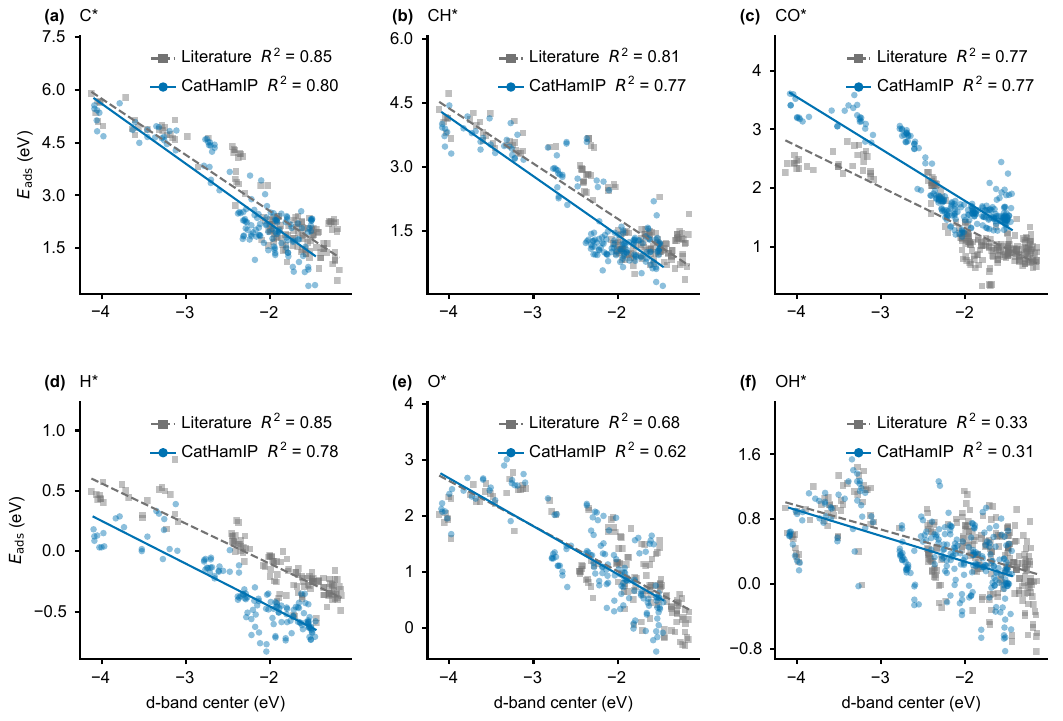}
\caption{Relationship between d-band center and adsorption energy on elemental metal and alloy surfaces.
(a) C*, (b) CH*, (c) CO*, (d) H*, (e) O*, and (f) OH*.
The horizontal axis gives the d-band center of the metal atoms forming the adsorption site on the clean surface, relative to the chemical potential $\mu_\mathrm{e}$.
The vertical axis gives the adsorption energy $E_\mathrm{ads}$ relative to gas-phase CH$_{4}$, H$_{2}$O, and H$_{2}$, as listed in Table~S7(a)~\cite{SM}; CO* is therefore referenced to CH$_{4}$ + H$_{2}$O $-$ 3H$_{2}$, unlike in Fig.~\ref{fig:4}, where it is referenced to CO.
``Literature'' denotes the DFT (BEEF-vdW) values reported by Andersen \textit{et~al.} \cite{andersen2019beyond}, and lines are least-squares linear fits.}
\label{fig:5}
\end{figure*}

On transition-metal surfaces, adsorption is generally stronger when $\varepsilon_d$ lies closer to $\mu_\mathrm{e}$ \cite{hammer1995reactivity,norskov2011dft}.
We examined this relationship by comparing CatHamIP predictions with literature values for the dataset reported by Andersen \textit{et~al.} for six adsorbates (C*, CH*, CO*, H*, O*, and OH*) on elemental metal, single-atom-alloy, and AB-alloy surfaces (1046 data points, Fig.~\ref{fig:5} and Sec.~S7~\cite{SM}) \cite{andersen2019beyond}.
The published $E_\mathrm{ads}$ and $\varepsilon_d$ were obtained from DFT calculations with Quantum ESPRESSO and the Bayesian error estimation functional with van der Waals correlation (BEEF-vdW) \cite{giannozzi2009qe,giannozzi2017qe,wellendorff2012beef}.
For CatHamIP, we obtained $E_\mathrm{ads}$ from single-point calculations with the geometries of both the adsorbed and clean surfaces held fixed at the literature structures, and we evaluated $\varepsilon_d$ (Sec.~\ref{sec:eval}).

CatHamIP reproduced negative slopes for all six adsorbates, as well as the differences among adsorbates: the slope was steepest for C*, and the correlation was weakest for OH* (Fig.~\ref{fig:5}).
Table~S7(b)~\cite{SM} gives the slopes, intercepts, and coefficients of determination of the regression lines.
Although these trends agreed with the literature, the absolute $E_\mathrm{ads}$ and $\varepsilon_d$ of CatHamIP differed systematically from the literature values.
For 1046 data points, the CatHamIP $\varepsilon_d$ values correlated strongly with literature values (correlation coefficient 0.99) but were lower by 0.24 eV on average, and $E_\mathrm{ads}$ values were generally higher than the published values for CO* and O* and lower for H*.
To clarify the origin of these differences, we performed DFT calculations with the same settings as for the CatHamIP training data for 16 structures of each of the six adsorbates and for 44 clean surfaces.
For the CO*, H*, and O* $E_\mathrm{ads}$ and $\varepsilon_d$, our DFT values also deviated from the literature values in the same directions, and CatHamIP and our DFT differed by MAEs of 0.07--0.10 eV and 0.05 eV, respectively (Sec.~S7, Fig.~S5, and Table~S7(c)~\cite{SM}).
Therefore, for these quantities, the differences from the literature values are likely to arise primarily from the DFT settings.

From separate predictions of $E_\mathrm{ads}$ and $\varepsilon_d$, CatHamIP reproduced the known physicochemical correlation between them, such as the slope of the regression line.
This suggests that CatHamIP can be used not only to predict individual quantities but also to analyze the relationships among them.

\subsection{Reaction path search and electronic structure analysis}
\label{sec:h2}

\begin{figure*}[t]
\includegraphics[width=\textwidth]{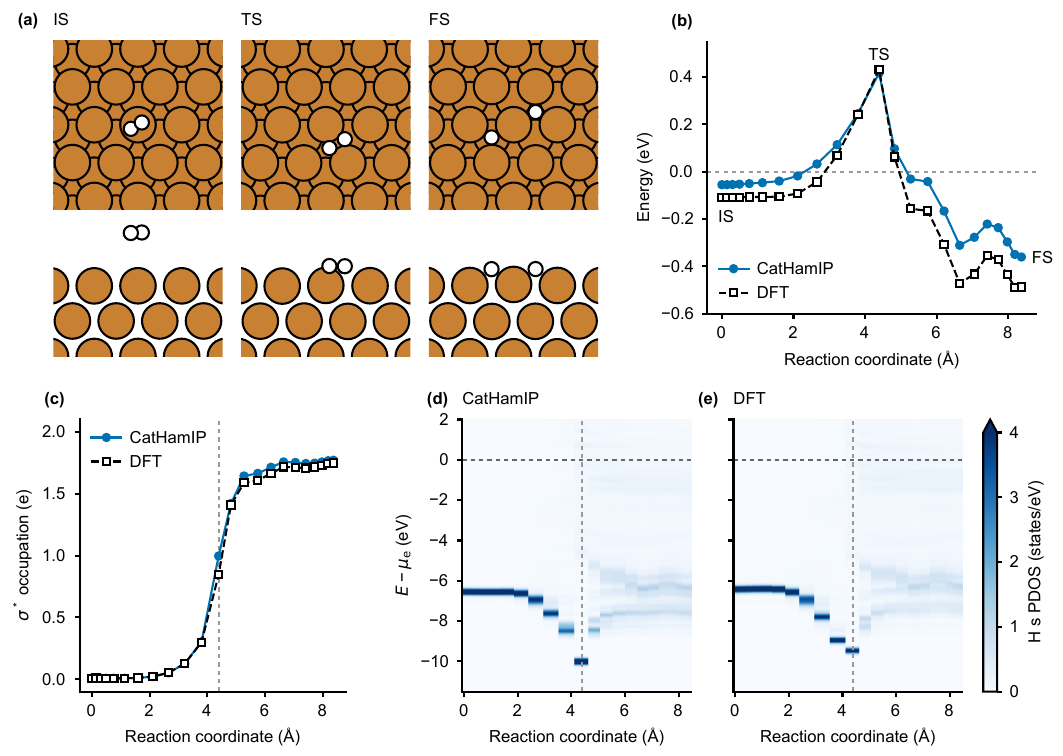}
\caption{Reaction path and electronic structure for the dissociative adsorption of H$_2$ on Cu(111).
(a) Top (upper) and side (lower) views of the IS, TS, and FS obtained by NEB with CatHamIP.
(b) Energy along the reaction coordinate, relative to the sum of gas-phase H$_2$ and the clean surface.
DFT values are single-point calculations for the same structures.
The reaction coordinate is the cumulative magnitude of the displacement of all atoms between adjacent images.
(c) Occupation of the out-of-phase combination of the s orbitals of the two H atoms ($\sigma^*$).
(d), (e) H s-orbital PDOS along the reaction coordinate from CatHamIP (d) and DFT (e).
In (d) and (e), energies are relative to the chemical potential $\mu_\mathrm{e}$, shown by the horizontal dashed lines.
In (c)--(e), the vertical dashed lines mark the TS.}
\label{fig:h2}
\end{figure*}

Reaction path analysis is important for obtaining activation barriers of catalytic reactions and for understanding how the electronic structure changes as a reaction proceeds.
We therefore examined the H$_2$ dissociative adsorption on Cu(111), which is a widely studied surface reaction \cite{hammer1994h2cu,diaz2009h2cu,kroes2017h2cuvib,doblhoffdier2017qmc,tchakoua2023sbh17}.
We located the reaction path from H$_2$ above a surface Cu atom (IS) to H atoms adsorbed at the adjacent fcc and hcp sites (FS) by climbing-image NEB calculations with CatHamIP and analyzed the electronic structure along the path with the same model [Fig.~\ref{fig:h2}(a) and Sec.~\ref{sec:neb}] \cite{henkelman2000cineb}.

At the TS, the H$_2$ center of mass was above a bridge site, with an H--H distance of 1.05~\AA{} and 1.16~\AA{} adsorption height.
The Hessian at the TS had only one negative eigenvalue (imaginary frequency 824$i$~cm$^{-1}$), confirming a first-order saddle point.
The activation energy relative to gas-phase H$_2$ and the clean surface was 0.417~eV, which is close to literature PBE values of 0.47--0.49~eV \cite{tchakoua2023sbh17}.
The DFT single-point energies of all NEB images also peaked at the CatHamIP TS image, at 0.432~eV [Fig.~\ref{fig:h2}(b)].
The mean absolute difference between the two methods over all images was 0.09~eV, and the difference up to the TS was at most 0.08~eV.
The shape of the energy profile after the TS, including the intermediate minimum and the small barrier, also agreed with DFT.
Beyond the TS, the CatHamIP image energies were up to 0.16~eV higher than the DFT values.

To examine the change in electronic structure during H--H bond breaking, we next examined the occupation of the anti-bonding $\sigma^*$ orbital of H$_2$ along the path.
The occupation obtained from the Hamiltonian matrix predicted by CatHamIP remained about 0.01--0.02 up to a reaction coordinate of about 2~\AA{}, rose sharply just before the TS, and reached 1.00 at the TS and 1.77 at the FS [Fig.~\ref{fig:h2}(c)].
The DFT occupation changed similarly, reaching 0.85 at the TS and 1.75 at the FS, and the two methods differed by at most 0.01 before the TS.
Because occupying the anti-bonding $\sigma^*$ orbital weakens the H--H bond, the increase in $\sigma^*$ occupation near the TS reflects the weakening and breaking of the H--H bond in the electronic structure, consistent with the orbital-interaction picture of H$_2$ dissociation \cite{simpson2026h2cu}.
In the H s-orbital PDOS, the $\sigma$ level of H$_2$, about 6.5~eV below $\mu_\mathrm{e}$ at the IS, shifted to lower energies as H$_2$ approached the surface.
The $\sigma$ level also appeared at the TS as a sharp level at $-10$~eV, below the Cu d band [Fig.~\ref{fig:h2}(d)].
After H--H bond cleavage, the H s states spread over $-8$ to $-6$~eV and hybridized with Cu states.
The DFT PDOS showed a similar change [Fig.~\ref{fig:h2}(e)], and CatHamIP thus reproduced the change in the electronic structure of H during the reaction.
The $\sigma$ level at the TS was at $-10.0$~eV with CatHamIP and $-9.45$~eV with DFT.
The occupation of the bonding $\sigma$ orbital of H$_2$ and $\varepsilon_d$ of the Cu atom beneath H$_2$ in the IS also followed the DFT tendency (Sec.~S8, Fig.~S6, and Table~S8~\cite{SM}).

CatHamIP thus provides both the reaction path and the changes in electronic structure along it.
Analyzing the electronic structure along a path obtained with an MLIP usually requires additional DFT calculations for the structures on the path, whereas CatHamIP performs both tasks with a single model.
Such analysis could help explain differences in activation barriers in terms of electronic structure for systems in which local electronic structure controls reactivity.

\begin{figure*}[!htbp]
\includegraphics[width=\textwidth]{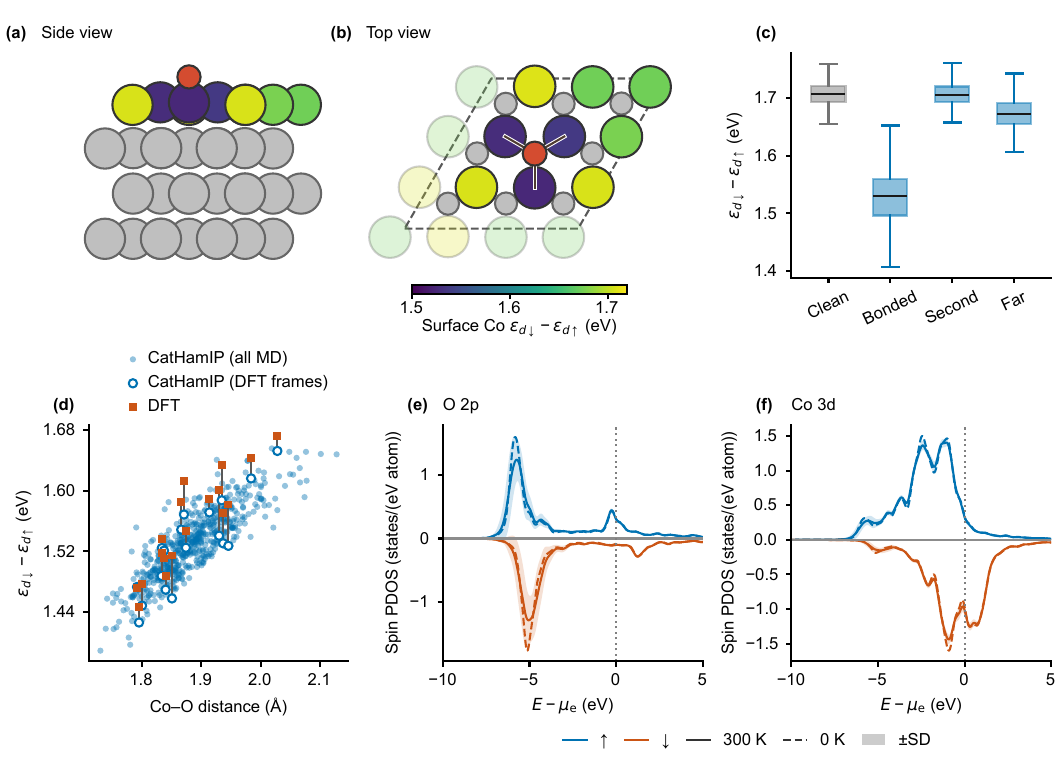}
\caption{Local electronic structure of O-covered Co(0001) along 300 K MD trajectories.
(a), (b) Side (a) and top (b) views of the $3\times3$ Co(0001) cell with one O atom at an hcp site (coverage of 1/9 ML); (a) shows the relaxed initial structure of the MD simulations.
Outermost-layer Co atoms are colored according to the mean exchange splitting at 300 K; deeper Co atoms are gray, and O is red. In (b), dashed lines mark the cell boundaries, and pale atoms are periodic images.
(c) Exchange splitting at 300 K for the clean surface and for Co atoms bonded to O (Bonded), in the next shell (Second), and far from O (Far) (Sec.~\ref{sec:md}).
Boxes show the median and interquartile range (IQR); whiskers extend to the most extreme values within 1.5 IQR, and outliers are omitted.
(d) Exchange splitting vs. Co--O distance for O-bonded Co atoms in 200 structures extracted from the 300 K MD trajectories.
For the six frames calculated with DFT (18 Co--O pairs), vertical lines connect CatHamIP and DFT values.
(e), (f) Spin-resolved PDOS projected onto the O 2p orbitals and onto the 3d orbitals of O-bonded Co.
The 300 K curves are means over the 200 structures, with standard deviations (SD) shaded, and the 0 K curves are for the relaxed structure.
Energies are relative to $\mu_\mathrm{e}$ of each structure (dotted line).}
\label{fig:6}
\end{figure*}

\subsection{Structural fluctuations and local electronic structure of a catalyst surface at finite temperature}
\label{sec:mdres}

To examine how structural fluctuations at finite temperature change the local electronic structure of a catalyst surface, we studied O-covered Co(0001), a surface not used for training.
We ran MD simulations at 300 K with CatHamIP and, for structures from the trajectories, calculated the d-band exchange splitting of surface Co atoms and the spin-resolved PDOS from the spin-polarized Hamiltonian matrices predicted by the same model (Fig.~\ref{fig:6} and Sec.~\ref{sec:md}).

The results are summarized in Fig.~\ref{fig:6}.
The MD results show that O remained near the hcp site in all four trajectories (Sec.~S9~\cite{SM}).
Averaged over the 300 K trajectories, the exchange splittings of Co atoms bonded directly to O were approximately 0.14 eV smaller than those of Co atoms far from O, and the change in the spin-polarized electronic structure upon O adsorption was concentrated near the adsorption site [Figs.~\ref{fig:6}(b) and \ref{fig:6}(c)].
The mean magnetic moment of Co atoms bonded directly to O was also smaller, 1.56~$\mu_\mathrm{B}$ compared with 1.73~$\mu_\mathrm{B}$ for Co atoms far from O (Sec.~S9~\cite{SM}).

For Co atoms bonded to O, the exchange splitting decreased as the Co--O distance shortened through thermal motion, with a correlation coefficient of 0.86 [Fig.~\ref{fig:6}(d)].
DFT calculations on six frames of the O-covered surface and one frame of the clean surface extracted from the MD trajectories also showed a decrease in the exchange splitting of O-bonded Co atoms and a positive correlation with the Co--O distance (Sec.~S9~\cite{SM}).
CatHamIP reproduced the positive correlation, and for the frames calculated with DFT, its slope of exchange splitting with respect to Co--O distance was 88\% of the DFT slope.

The results also show that thermal fluctuations affected the PDOS; in the PDOS averaged over structures from the 300 K MD trajectories, the main O 2p peak, approximately 5--6 eV below $\mu_\mathrm{e}$, was less intense and broader than in the relaxed 0 K structure [Fig.~\ref{fig:6}(e)].
The main shape of the 3d PDOS of O-bonded Co was retained [Fig.~\ref{fig:6}(f)].

The above results show that integrated prediction of interatomic interactions and electronic structure is useful for analyzing catalyst surfaces at finite temperature.
CatHamIP makes it possible to compute the electronic structure of each frame along an MD trajectory, obtain its mean and fluctuations, and relate the statistical distribution of structures to changes in electronic structure, without self-consistent DFT calculations for individual frames.
This feature is useful in analyzing electronic structure properties at finite temperatures.

\section{Conclusions}
\label{sec:conclusions}

We developed CatHamIP, a unified machine-learning model that predicts energy, forces, and stress (EFS) and spin-polarized Kohn--Sham Hamiltonian matrices from a single equivariant graph neural network. We validated it on metal surfaces and adsorbates.
With 42\% fewer parameters than the combination of the standalone MLIP and Hamiltonian models, CatHamIP achieved accuracy close to that of the standalone models for both EFS and electronic structure, with MAEs of about 0.1 eV or less for adsorption energies, band energies, and d-band centers on surface test structures.
The training procedure that includes knowledge distillation of Hamiltonian matrices also enabled CatHamIP to predict the d-band centers of adsorption sites on a predominantly alloy external dataset with an MAE of 0.147 eV.

Using the same model, we reproduced the trends of the literature values or DFT for the correlation between adsorption energies and d-band centers on metal and alloy surfaces, the increase in $\sigma^*$ occupation along the H$_2$ dissociation path on Cu(111), and the correlation between Co--O distance fluctuations and exchange splitting on O-covered Co(0001).
These results show that the electronic structure along geometry optimizations, reaction paths, and MD trajectories can be analyzed with the same model without additional DFT calculations.

Our validation focused on transition metal elements and their alloy surfaces.
Because the inputs of CatHamIP are limited to element types and atomic structure, the current model cannot distinguish configurations of the same structure that differ in spin orientation, such as ferromagnetic and antiferromagnetic orderings.
Extending the training data and the scope of the model is expected to enable applications to a wider range of catalytic materials, such as metal oxide surfaces, metal--support interfaces, and catalyst nanoparticles.
CatHamIP provides a computational foundation that connects the exploration of catalytic materials based on atomic structure and energetics with electronic structure analysis.

\begin{acknowledgments}
This study was carried out using the TSUBAME4.0 supercomputer at the Institute of Science Tokyo.
\par\vspace*{\fill}
\end{acknowledgments}

\section*{Data Availability}

The external datasets used in this study are publicly available: bulk structures from MatPES~\cite{kaplan2025matpes}, structures of AlloyMix-Ads from AQCat25~\cite{allam2026aqcat25}, structures of FCC5-Ads from the SevenNet-Omni datasets~\cite{kim2026sevennetomni,kim2025sevennetdata}, and the structures and literature values of Andersen \textit{et~al.}~\cite{andersen2019beyond,andersen2019nomad}.
The weights of the teacher model Uni-HamGNN are also publicly available~\cite{zhong2026unihamgnn,zhong2025unihamgnnweights}.
The teacher Hamiltonian matrices used for knowledge distillation and the DFT data used for fine-tuning and evaluation will be made publicly available upon publication.
CatHamIP is publicly available on the authors' GitHub~\cite{cathamipcode}.

\nocite{liu2026matcalc,
        riebesell2025discovery,
        pota2026kappa,
        wang2021wbm,
        jain2013materialsproject,
        dejong2015elastic,
        cavignac2026alexandria,
        loew2025phonons,
        togo2015thermal,
        seko2015kappa}

\bibliography{references,notes}

\end{document}


\title{Supplemental Material for ``CatHamIP: A Unified Machine Learning Interatomic Potential and Electronic Hamiltonian Model for Heterogeneous Catalysis''}
\author{Taishiro Wakamiya}
\author{Atsushi Ishikawa}
\affiliation{Department of Transdisciplinary Science and Engineering, School of Environment and Society, Institute of Science Tokyo, Meguro-ku, Tokyo, Japan}
\maketitle

\section{Initial magnetic moments, reference solutions, and basis sets}
\label{sec:s1}

For fine-tuning structures calculated from more than one initial magnetic configuration, the converged DFT solution with the lowest total energy was used as the reference.
By default, the initial atomic magnetic moments were parallel, with 3.5 $\mu_\mathrm{B}$/atom for Fe, 2.0 for Co, 1.0 for Ni, 5.0 for Cr, Mn, Mo, V, W, and Ce, and 0.6 for all other elements.
Bulk calculations used only this configuration.
For clean elemental-metal and ordered-alloy surfaces containing Fe, Co, or Ni, we also used a parallel configuration with 5.0, 3.0, and 2.0 $\mu_\mathrm{B}$/atom for Fe, Co, and Ni, respectively.
For near-surface-alloy, skin-alloy, and Pt-based surface structures containing Cr or Mn, we also used a configuration in which the initial magnetic moments on roughly half of the Cr and Mn atoms pointed in each direction.
Table~\ref{tab:1} gives the PAO basis, pseudopotential, and number of valence electrons for each element.

\begingroup
\small
\setlength{\tabcolsep}{2pt}
\renewcommand{\arraystretch}{1.13}
\setlength{\LTcapwidth}{\linewidth}
\begin{longtable}{@{}l l l c @{\hspace{3mm}}l l l c@{}}
\caption{PAO basis, pseudopotential, and number of valence electrons for each of the 77 elements.
We used the hard pseudopotentials for Fe, Co, Ni, Cu, and Zn.}\label{tab:1}\\
\toprule
\textbf{Element} & \textbf{PAO basis} & \textbf{Pseudopotential} & \textbf{\shortstack{Valence\\electrons}} & \textbf{Element} & \textbf{PAO basis} & \textbf{Pseudopotential} & \textbf{\shortstack{Valence\\electrons}} \\
\midrule
\endfirsthead
\multicolumn{8}{l}{TABLE~S1. (Continued)}\\
\toprule
\textbf{Element} & \textbf{PAO basis} & \textbf{Pseudopotential} & \textbf{\shortstack{Valence\\electrons}} & \textbf{Element} & \textbf{PAO basis} & \textbf{Pseudopotential} & \textbf{\shortstack{Valence\\electrons}} \\
\midrule
\endhead
\bottomrule
\endfoot
H & H6.0-s2p1 & H\_PBE19 & 1 & Zr & Zr7.0-s3p2d2 & Zr\_PBE19 & 12 \\
He & He8.0-s2p1 & He\_PBE19 & 2 & Nb & Nb7.0-s3p2d2 & Nb\_PBE19 & 13 \\
Li & Li8.0-s3p2 & Li\_PBE19 & 3 & Mo & Mo7.0-s3p2d2 & Mo\_PBE19 & 14 \\
Be & Be7.0-s2p2 & Be\_PBE19 & 2 & Tc & Tc7.0-s3p2d2 & Tc\_PBE19 & 15 \\
B & B7.0-s2p2d1 & B\_PBE19 & 3 & Ru & Ru7.0-s3p2d2 & Ru\_PBE19 & 14 \\
C & C6.0-s2p2d1 & C\_PBE19 & 4 & Rh & Rh7.0-s3p2d2 & Rh\_PBE19 & 15 \\
N & N6.0-s2p2d1 & N\_PBE19 & 5 & Pd & Pd7.0-s3p2d2 & Pd\_PBE19 & 16 \\
O & O6.0-s2p2d1 & O\_PBE19 & 6 & Ag & Ag7.0-s3p2d2 & Ag\_PBE19 & 17 \\
F & F6.0-s2p2d1 & F\_PBE19 & 7 & Cd & Cd7.0-s3p2d2 & Cd\_PBE19 & 12 \\
Ne & Ne9.0-s2p2d1 & Ne\_PBE19 & 8 & In & In7.0-s3p2d2 & In\_PBE19 & 13 \\
Na & Na9.0-s3p2d1 & Na\_PBE19 & 9 & Sn & Sn7.0-s3p2d2 & Sn\_PBE19 & 14 \\
Mg & Mg9.0-s3p2d1 & Mg\_PBE19 & 8 & Sb & Sb7.0-s3p2d2 & Sb\_PBE19 & 15 \\
Al & Al7.0-s2p2d1 & Al\_PBE19 & 3 & Te & Te7.0-s3p2d2f1 & Te\_PBE19 & 16 \\
Si & Si7.0-s2p2d1 & Si\_PBE19 & 4 & I & I7.0-s3p2d2f1 & I\_PBE19 & 7 \\
P & P7.0-s2p2d1 & P\_PBE19 & 5 & Xe & Xe11.0-s3p2d2 & Xe\_PBE19 & 8 \\
S & S7.0-s2p2d1 & S\_PBE19 & 6 & Cs & Cs12.0-s3p2d2 & Cs\_PBE19 & 9 \\
Cl & Cl7.0-s2p2d1 & Cl\_PBE19 & 7 & Ba & Ba10.0-s3p2d2 & Ba\_PBE19 & 10 \\
Ar & Ar9.0-s2p2d1 & Ar\_PBE19 & 8 & La & La8.0-s3p2d2f1 & La\_PBE19 & 11 \\
K & K10.0-s3p2d1 & K\_PBE19 & 9 & Ce & Ce8.0-s3p2d2f1 & Ce\_PBE19 & 12 \\
Ca & Ca9.0-s3p2d1 & Ca\_PBE19 & 10 & Pr & Pr8.0-s3p2d2f1 & Pr\_PBE19 & 13 \\
Sc & Sc9.0-s3p2d1 & Sc\_PBE19 & 11 & Nd & Nd8.0-s3p2d2f1 & Nd\_PBE19 & 14 \\
Ti & Ti7.0-s3p2d1 & Ti\_PBE19 & 12 & Pm & Pm8.0-s3p2d2f1 & Pm\_PBE19 & 15 \\
V & V6.0-s3p2d1 & V\_PBE19 & 13 & Sm & Sm8.0-s3p2d2f1 & Sm\_PBE19 & 16 \\
Cr & Cr6.0-s3p2d1 & Cr\_PBE19 & 14 & Dy & Dy8.0-s3p2d2f1 & Dy\_PBE19 & 20 \\
Mn & Mn6.0-s3p2d1 & Mn\_PBE19 & 15 & Ho & Ho8.0-s3p2d2f1 & Ho\_PBE19 & 21 \\
Fe & Fe5.5H-s3p2d1 & Fe\_PBE19H & 16 & Lu & Lu8.0-s3p2d2f1 & Lu\_PBE19 & 11 \\
Co & Co6.0H-s3p2d1 & Co\_PBE19H & 17 & Hf & Hf9.0-s3p2d2f1 & Hf\_PBE19 & 12 \\
Ni & Ni6.0H-s3p2d1 & Ni\_PBE19H & 18 & Ta & Ta7.0-s3p2d2f1 & Ta\_PBE19 & 13 \\
Cu & Cu6.0H-s3p2d1 & Cu\_PBE19H & 19 & W & W7.0-s3p2d2f1 & W\_PBE19 & 12 \\
Zn & Zn6.0H-s3p2d1 & Zn\_PBE19H & 20 & Re & Re7.0-s3p2d2f1 & Re\_PBE19 & 15 \\
Ga & Ga7.0-s3p2d2 & Ga\_PBE19 & 13 & Os & Os7.0-s3p2d2f1 & Os\_PBE19 & 14 \\
Ge & Ge7.0-s3p2d2 & Ge\_PBE19 & 4 & Ir & Ir7.0-s3p2d2f1 & Ir\_PBE19 & 15 \\
As & As7.0-s3p2d2 & As\_PBE19 & 15 & Pt & Pt7.0-s3p2d2f1 & Pt\_PBE19 & 16 \\
Se & Se7.0-s3p2d2 & Se\_PBE19 & 6 & Au & Au7.0-s3p2d2f1 & Au\_PBE19 & 17 \\
Br & Br7.0-s3p2d2 & Br\_PBE19 & 7 & Hg & Hg8.0-s3p2d2f1 & Hg\_PBE19 & 18 \\
Kr & Kr10.0-s3p2d2 & Kr\_PBE19 & 8 & Tl & Tl8.0-s3p2d2f1 & Tl\_PBE19 & 19 \\
Rb & Rb11.0-s3p2d2 & Rb\_PBE19 & 9 & Pb & Pb8.0-s3p2d2f1 & Pb\_PBE19 & 14 \\
Sr & Sr10.0-s3p2d2 & Sr\_PBE19 & 10 & Bi & Bi8.0-s3p2d2f1 & Bi\_PBE19 & 15 \\
Y & Y10.0-s3p2d2 & Y\_PBE19 & 11 &  &  &  &  \\
\end{longtable}
\endgroup

\FloatBarrier

\section{Datasets and splits}
\label{sec:s2}

Table~\ref{tab:2} gives the numbers of structures in each dataset and split.

\begin{table}[htbp]
\centering\small
\setlength{\tabcolsep}{3pt}
\renewcommand{\arraystretch}{1.15}
\renewcommand{\thetable}{S2(a)}
\caption{Number of structures in the fine-tuning and evaluation datasets and number of atoms per structure.
The full dataset contains 77 elements, and the surface systems contain 21 (H, C, N, O, Fe, Co, Ni, Cu, Ru, Rh, Pd, Ag, Ir, Pt, Au, Cr, Mn, Mo, W, Re, and Os).
The 16 gas-phase species are H$_{2}$, H$_{2}$O, N$_{2}$, NH$_{3}$, NH$_{2}$, CO, CO$_{2}$, CH$_{4}$, CH$_{3}$, C$_{2}$H$_{4}$, CHO, COOH, NO, O$_{2}$, OH, and OOH.}
\label{tab:2}
\begin{tabular}{@{}lrrrrr@{}}
\toprule
\textbf{Type} & \textbf{Training} & \textbf{Validation} & \textbf{Test} & \textbf{Total} & \textbf{Atoms (median)} \\
\midrule
Adsorbed surfaces & 1508 & 152 & 139 & 1799 & 17--42 (27) \\
Clean surfaces & 199 & 27 & 31 & 257 & 16--36 (24) \\
Bulk & 800 & 100 & 100 & 1000 & 1--32 (13) \\
Gas-phase molecules & 16 & 0 & 0 & 16 & 2--6 (3) \\
Total & 2523 & 279 & 270 & 3072 & \\
\bottomrule
\end{tabular}
\end{table}

Table~\ref{tab:2b} gives the composition of the surface systems.
For elemental-metal and ordered-alloy surfaces and for near-surface and skin alloys, structures in which the adsorbate desorbed or its intramolecular bonds changed during the SevenNet-Omni relaxation (Sec.~\ref{M-sec:data} of the main text) were excluded from the candidates.
Structures on elemental-metal and ordered-alloy surfaces were sampled from the candidates on elemental and binary ordered-alloy surfaces of 11 metals, excluding fcc(211) surfaces, by stratification over surface, adsorbate, and adsorbate height.
Near-surface alloys are surfaces in which the second layer of the (111) and (100) surfaces of Pt, Pd, Ir, Rh, Au, Ag, and Cu is replaced by another metal.
Skin alloys are L1$_2$- and L1$_0$-ordered alloys of Pt or Pd with Cr, Mn, Fe, Co, Ni, Ru, Rh, or Ir, with an outermost layer of Pt or Pd.
Near-surface and skin alloys were sampled together by stratification over host, substituent metal, facet, cell size, adsorbate, and adsorbate height.
Pt-based surfaces comprise clean and adsorbed structures of Pt, Pt-alloy, and Pt skin-alloy surfaces, all included in the training set.

\begin{table}[htbp]
\centering\small
\setlength{\tabcolsep}{3pt}
\renewcommand{\arraystretch}{1.15}
\renewcommand{\thetable}{S2(b)}
\caption{Number of surface structures by surface type.}
\label{tab:2b}
\begin{tabular}{@{}l l rrrr@{}}
\toprule
\textbf{Surface type} & \textbf{Structure} & \textbf{Training} & \textbf{Validation} & \textbf{Test} & \textbf{Total} \\
\midrule
Elemental-metal and ordered-alloy surfaces & Adsorbed & 1045 & 100 & 90 & 1235 \\
 & Clean & 78 & 14 & 18 & 110 \\
Near-surface alloys & Adsorbed & 292 & 36 & 33 & 361 \\
 & Clean & 73 & 9 & 9 & 91 \\
Skin alloys & Adsorbed & 119 & 16 & 16 & 151 \\
 & Clean & 30 & 4 & 4 & 38 \\
Pt-based surfaces (Pt, Pt alloys, and Pt skin alloys) & Adsorbed & 52 & 0 & 0 & 52 \\
 & Clean & 18 & 0 & 0 & 18 \\
Total & & 1707 & 179 & 170 & 2056 \\
\bottomrule
\end{tabular}
\end{table}

For the elemental-metal and ordered-alloy surfaces, we split the data by parent surface, defined by the metal or compound, phase, and Miller indices.
Of the 56 parent surfaces, the training, validation, and test sets contain 40, 7, and 9, respectively.
The 9 test parent surfaces were Co(0001), Ni(111), Au(111), Cu(110), Ir(111), Ru(0001), Au$_{3}$Pd, Cu$_{3}$Pd, and Fe$_{3}$Pd [all alloys were (111) surfaces].
The validation parent surfaces were Fe(110), Pd(111), Pt(110), Rh(111), CoPt$_{3}$, CuPt$_{7}$, and FePd.
For the near-surface and skin alloys, the unit of splitting was the clean surface, defined by host, substituent metal, facet, and cell (103 training, 13 validation, and 13 test surfaces).
The test surfaces of the near-surface alloys were Ag--Co(100), Ag--Os(111), Au--Fe(100), Au--Ir(111), Cu--Os(111), Cu--Rh(100), Pd--Mn(100), Pd--Ru(111), and Rh--Fe(111), with the host followed by the second-layer metal.
Those of the skin alloys were Pd$_{3}$Cr(111), Pt$_{3}$Cr(100), Pt$_{3}$Rh(100), and PtRu(100).

\begin{table}[htbp]
\centering\small
\setlength{\tabcolsep}{3pt}
\renewcommand{\arraystretch}{1.15}
\renewcommand{\thetable}{S2(c)}
\caption{Gas-phase references for $E_\mathrm{ads}$ in the fine-tuning dataset and test set.}
\label{tab:2c}
\begin{tabular}{@{}llll@{}}
\toprule
\textbf{Adsorbate} & \textbf{Gas-phase reference} & \textbf{Adsorbate} & \textbf{Gas-phase reference} \\
\midrule
H* & $\tfrac12$H$_{2}$ & NH$_{2}$* & NH$_{3}$ $-$ $\tfrac12$H$_{2}$ \\
C* & CH$_{4}$ $-$ 2H$_{2}$ & NH$_{3}$* & NH$_{3}$ \\
N* & $\tfrac12$N$_{2}$ & CH$_{3}$* & CH$_{4}$ $-$ $\tfrac12$H$_{2}$ \\
O* & $\tfrac12$O$_{2}$ & CH$_{4}$* & CH$_{4}$ \\
OH* & H$_{2}$O $-$ $\tfrac12$H$_{2}$ & CHO* & CO $+$ $\tfrac12$H$_{2}$ \\
CO* & CO & COOH* & CO$_{2}$ $+$ $\tfrac12$H$_{2}$ \\
NO* & NO & OOH* & O$_{2}$ $+$ $\tfrac12$H$_{2}$ \\
N$_{2}$* & N$_{2}$ & C$_{2}$H$_{4}$* & C$_{2}$H$_{4}$ \\
H$_{2}$O* & H$_{2}$O &  &  \\
\bottomrule
\end{tabular}
\end{table}

For each external dataset, we followed the gas-phase references of the original dataset, AQCat25 for AlloyMix-Ads \cite{allam2026aqcat25} and SevenNet-Omni for FCC5-Ads \cite{kim2026sevennetomni}, as listed in Table~\ref{tab:2d}.
We computed gas-phase molecular energies separately with DFT and with each model.
For AlloyMix-Ads, the gas-phase molecules (H$_2$, H$_2$O, CO, and N$_2$) had the same structures as in the fine-tuning data; for FCC5-Ads, we used the gas-phase molecules of the original dataset (H$_2$, H$_2$O, and CO).
The parts of the external datasets that are independent of the training data are therefore the structures of the adsorbed and clean surfaces.
Because some gas-phase references differ from those in Table~\ref{tab:2c}, and so do the contributions of gas-phase molecular errors to adsorption energy errors, $E_\mathrm{ads}$ MAEs should be compared between the test set and the external datasets with care.

\begin{table}[htbp]
\centering\small
\setlength{\tabcolsep}{3pt}
\renewcommand{\arraystretch}{1.15}
\renewcommand{\thetable}{S2(d)}
\caption{Gas-phase references for adsorption energies in the external datasets.}
\label{tab:2d}
\begin{tabular}{@{}lll@{}}
\toprule
\textbf{Adsorbate} & \textbf{AlloyMix-Ads} & \textbf{FCC5-Ads} \\
\midrule
H* & $\tfrac12$H$_{2}$ & $\tfrac12$H$_{2}$ \\
N* & $\tfrac12$N$_{2}$ & --- \\
O* & H$_{2}$O $-$ H$_{2}$ & H$_{2}$O $-$ H$_{2}$ \\
OH* & H$_{2}$O $-$ $\tfrac12$H$_{2}$ & H$_{2}$O $-$ $\tfrac12$H$_{2}$ \\
CO* & CO & CO \\
C* & CO $+$ H$_{2}$ $-$ H$_{2}$O & --- \\
CH* & CO $+$ $\tfrac32$H$_{2}$ $-$ H$_{2}$O & --- \\
NH* & $\tfrac12$N$_{2}$ $+$ $\tfrac12$H$_{2}$ & --- \\
NO* & H$_{2}$O $+$ $\tfrac12$N$_{2}$ $-$ H$_{2}$ & --- \\
\bottomrule
\end{tabular}
\end{table}

\FloatBarrier

\section{Model architecture and training conditions}
\label{sec:s3}

Figure~\ref{M-fig:1}(c) of the main text shows the overall CatHamIP architecture.
Figure~\ref{fig:1} details the shared GNN block, and Fig.~\ref{fig:2} details the Hamiltonian and spin output heads.
Table~\ref{tab:3} summarizes the main settings, and Table~\ref{tab:3b} lists the training conditions of both stages.

\begin{table}[htbp]
\centering\small
\setlength{\tabcolsep}{3pt}
\renewcommand{\arraystretch}{1.15}
\renewcommand{\thetable}{S3(a)}
\caption{Main model settings.}
\label{tab:3}
\begin{tabular}{@{}p{.30\linewidth}p{.66\linewidth}@{}}
\toprule
\textbf{Parameter} & \textbf{Value} \\
\midrule
Maximum angular degree $L$ & 6 [$(L+1)^2=49$ real spherical harmonic coefficients] \\
Feature channels $C$ & 64 \\
Layers of the shared GNN block & 4 \\
Edge cutoff radius $r_c$ & 5 \AA{} \\
Coefficients kept in the edge frame & $-2\le m\le2$ (29) \\
Radial edge basis & 64 Gaussian functions centered from 0 to 5 \AA{}; polynomial envelope \\
Pairs in the $\Delta H$ output head & Pairs with overlapping PAOs ($r_{ij}<R_i+R_j$) \\
Coefficients kept in the pair frame & $-4\le m\le4$ (43) \\
Radial basis of the $\Delta H$ output head & 96 Gaussian functions centered from 0 to 12 \AA{} \\
Natural and pseudo channels & 64 each (128 output channels of the second convolution) \\
Orbitals & Up to 26 per element in 8 shells (3 s, 2 p, 2 d, and 1 f); only the orbitals in the basis of each element are used \\
Element embeddings of the spin output head & 16-dimensional, separate for magnetic moments and exchange fields \\
Neighbors for the exchange field & Atoms with overlapping PAOs within 6 \AA{} \\
Radial basis of the exchange field & 32 Gaussian functions centered from 0 to 6 \AA{} \\
Multilayer perceptrons (MLPs) & Hidden width 64 with SiLU. Radial MLPs: 2 hidden layers with LayerNorm. EFS, $g_i$, and $\phi$: 2 hidden layers. $\gamma_i$ and $f_\mathrm{own}$: 1 hidden layer \\
Trainable parameters & 10728747 (shared network 7857280, EFS output head 8385, $\Delta H$ output head 2820928, spin difference 25592, magnetic moments 16562) \\
Parameters of the standalone models & Standalone MLIP 7865665; standalone Hamiltonian model 10720362 (total 18586027) \\
\bottomrule
\end{tabular}
\end{table}

\begin{table}[htbp]
\centering\small
\setlength{\tabcolsep}{3pt}
\renewcommand{\arraystretch}{1.15}
\renewcommand{\thetable}{S3(b)}
\caption{Training conditions of CatHamIP.}
\label{tab:3b}
\begin{tabular}{@{}p{.40\linewidth}p{.28\linewidth}p{.28\linewidth}@{}}
\toprule
\textbf{Parameter} & \textbf{Pretraining} & \textbf{Fine-tuning} \\
\midrule
Epochs & 100 & 40 \\
Optimizer & AdamW with AMSGrad & AdamW with AMSGrad \\
Peak learning rate: shared GNN & $3\times10^{-3}$ & $3\times10^{-5}$ \\
Peak learning rate: EFS and Hamiltonian heads & $3\times10^{-3}$ & $1\times10^{-4}$ \\
Peak learning rate: spin head & --- & $1\times10^{-3}$ \\
Warmup epochs & 2 & 2 \\
Learning rate schedule & Cosine decay to 1\% of peak & Cosine decay to 1\% of peak \\
Weight decay & $10^{-5}$ & $10^{-5}$ \\
Gradient clipping (global $L_2$ norm) & 2 & 2 \\
Maximum batch size: EFS & 2048 atoms, 524288 edges & --- \\
Maximum batch size: Hamiltonian matrices & 16 structures, 24576 atom pairs & --- \\
Maximum batch size: atom pairs with overlapping PAOs & --- & 10000 \\
\bottomrule
\end{tabular}
\end{table}

\subsection*{Atomic features and edges}

The features of atom $i$ are $x_i\in\mathbb{R}^{(L+1)^2\times C}$, the real spherical harmonic coefficients ordered by $\ell$.
An edge from atom $j$ to $i$ has vector $\mathbf{d}_{ij}=\mathbf{r}_j-\mathbf{r}_i+\mathbf{T}$, where $\mathbf{T}$ is a lattice translation.
The atomic graph comprises edges between atoms with $r_{ij}=|\mathbf{d}_{ij}|$ below the cutoff radius $r_c=5$ \AA{}.
The edge features concatenate a Gaussian basis for distance and the element embeddings at both ends,
\[
f_{ij} = \left[ G(r_{ij});\ e^{\mathrm{src}}_{Z_j};\ e^{\mathrm{dst}}_{Z_i} \right] \in \mathbb{R}^{192}, \qquad G_k(r) = \exp\!\left[ -\frac{(r - \mu_k)^2}{2(2\Delta)^2} \right].
\]
Here $\mu_k$ denotes the 64 centers evenly spaced from 0 to 5 \AA{}, and $\Delta$ is their spacing.
Edge contributions are multiplied by an envelope $\chi(x)=1-21x^5+35x^6-15x^7$ for $x=r/r_c<1$, and 0 otherwise.

\subsection*{Embedding}

Atomic features are initialized as $x_i^{(0)}=[e_{Z_i},0,\ldots,0]$, with the element embedding in the $\ell=0$ coefficient.
In the edge-degree embedding, $m=0$ coefficients for each $\ell$ generated from the edge features are transformed from the edge frame to the original frame and summed over neighbors:
\[
x_i \leftarrow x_i + \frac{1}{5} \sum_j \chi(r_{ij}/r_c)\, D_{ij}^{\top} \left[ \mathrm{MLP}_{\mathrm{deg}}(f_{ij}) \right]_{m=0}.
\]
$D_{ij}$ comprises the 29 rows with $|m|\le2$ of the Wigner matrix for the rotation aligning the edge direction $\hat{\mathbf{d}}_{ij}$ with the coordinate axis.

\begin{figure}[htbp]
\centering
\includegraphics[width=\textwidth]{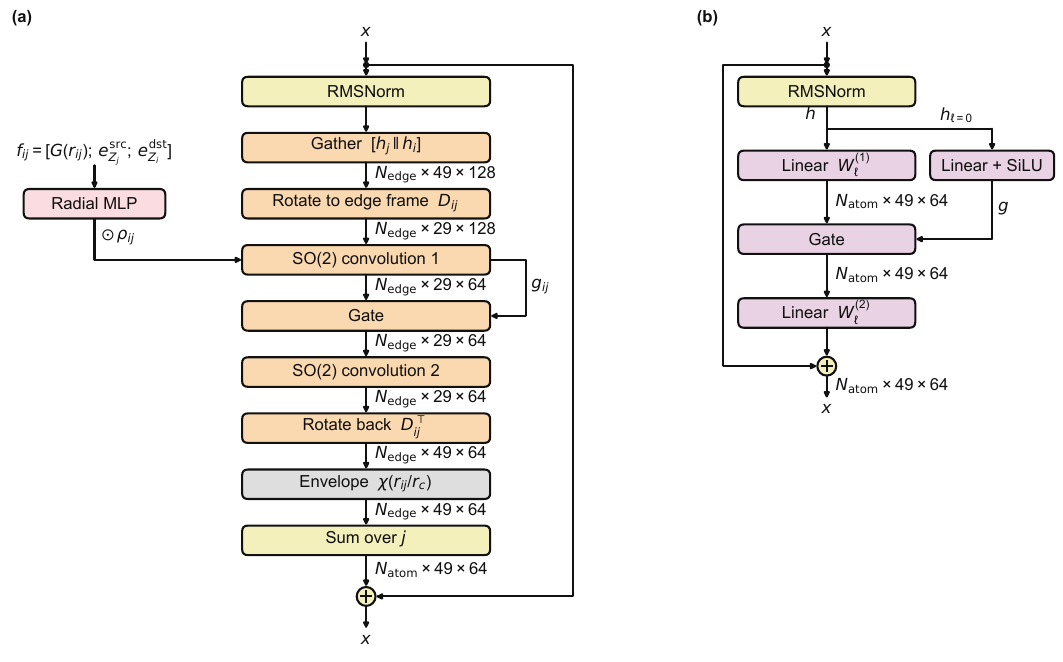}
\caption{Shared GNN block (1 of 4 layers).
(a) Edge convolution.
Atomic features at both endpoints are rotated into the edge frame.
After a radially weighted SO(2) convolution, gating, and a second SO(2) convolution, the features are rotated back, multiplied by the envelope, and summed over neighbors.
(b) Atom-wise transformation.
Symbols beside arrows give array shapes ($N_\mathrm{edge}$ is the number of edges). $\oplus$ denotes addition to the input.}
\label{fig:1}
\end{figure}

\subsection*{Shared GNN block (Fig.~\ref{fig:1})}

Each layer comprises an edge convolution and an atom-wise transformation, each with input normalization and a residual connection.
For normalization (RMSNorm), we subtract the channel mean of the $\ell=0$ coefficients and apply
\[
\mathrm{Norm}(x)_{\ell m c} = \frac{w_{\ell c}\, x_{\ell m c}}{\sqrt{n + \epsilon}}, \qquad n = \frac{1}{C} \sum_{c} \sum_{\ell m} \frac{x_{\ell m c}^2}{(2\ell + 1)(L + 1)}.
\]
A bias is added only to the $\ell=0$ component ($\epsilon=10^{-5}$).
In the edge convolution, the normalized endpoint features $h=\mathrm{Norm}_1(x)$ are concatenated and rotated into the edge frame, giving $\tilde m_{ij}=D_{ij}[h_j\Vert h_i]\in\mathbb{R}^{29\times128}$.
The first SO(2) convolution multiplies by radial weights $\rho_{ij}=\mathrm{MLP}_{\mathrm{rad}}(f_{ij})$ generated from edge features, then applies a linear transformation for each $m$:
\[
\begin{aligned}
\bigl[g_{ij};\ y^{0}_{ij}\bigr] &= W_0 \left( \tilde{m}^{0}_{ij} \odot \rho^{0}_{ij} \right) + b_0, \\
y^{\pm m}_{ij} &= W_m \left( \tilde{m}^{\pm m}_{ij} \odot \rho^{m}_{ij} \right) \quad (m = 1, 2).
\end{aligned}
\]
The same $W_m$ is used for $+m$ and $-m$ without a term mixing them.
This preserves reflection symmetry in planes containing the bond axis.
The activation is SiLU for the $\ell=0$, $m=0$ component and a gate $\sigma(g_{ij,\ell})$, where $\sigma$ is the sigmoid function, for the same $\ell$ for the other components.
A second SO(2) convolution (64 to 64 channels) has no radial weights, and its output $z_{ij}$ is aggregated over neighbors in the original frame:
\[
x_i \leftarrow x_i + \sum_j \chi(r_{ij}/r_c)\, D_{ij}^{\top} z_{ij}.
\]
For the atom-wise transformation, the $\ell=0$ component of $h=\mathrm{Norm}_2(x)$ generates a gate $g=\mathrm{SiLU}(W_s h_0+b_s)\in\mathbb{R}^{6\times64}$.
The activation is applied between the two linear transformations $W^{(1)}_\ell$ and $W^{(2)}_\ell$ for each $\ell$.
SiLU and bias terms are used for $\ell=0$, and the gate $\sigma(g_\ell)$ for $\ell\ge1$:
\[
x_\ell \leftarrow x_\ell + W^{(2)}_\ell\, \mathrm{Gate}_g\!\left( W^{(1)}_\ell h_\ell \right).
\]
We denote the features normalized again after the 4 layers by $\tilde{x}_i$.
The EFS, Hamiltonian, and spin output heads use the same $\tilde{x}_i$; the EFS and spin output heads use only its $\ell=0$ component.

\subsection*{EFS output head}

The atomic energy is predicted from the rotationally invariant features as $E_i=s\,\mathrm{MLP}(\tilde{x}_{i,\ell=0})+e_0[Z_i]$, where the global scale factor $s$ and elemental reference energies $e_0$ are fixed.

\subsection*{\texorpdfstring{$\Delta H$}{ΔH} output head [Fig.~\ref{fig:2}(a)]}

Pair features are defined for all directed atom pairs with overlapping PAOs, $r_{ij}<R_i+R_j$, where $R_i$ is the PAO cutoff radius of atom $i$, including pairs with periodic images.
Endpoint features are concatenated and rotated to the pair frame by $D^{\mathrm{pair}}_{ij}$, which comprises the 43 rows with $|m|\le4$ of the Wigner matrix for the rotation aligning the pair direction with the coordinate axis.
They then undergo 2 SO(2) convolutions of the same form as in the shared network.
Radial weights are generated from 96 Gaussian distance functions centered from 0 to 12 \AA{} and from element embeddings separate from those of the shared network.
The natural channels are half of the output channels of the second convolution, and the pseudo channels are the other half transformed by $J$; the orbital blocks are constructed from both in the original frame [Table~\ref{tab:3} gives the numbers of channels].
$J$ sets the $m=0$ components to zero and maps $(x_{+m},x_{-m})\mapsto(-x_{-m},x_{+m})$ for $m\ge1$.
The block for orbital shells $\alpha$ and $\beta$, of angular momenta $l_\alpha$ and $l_\beta$, is assembled as
\[
B^{\alpha\beta}_{\mu\nu} = \sum_{\ell = |l_\alpha - l_\beta|}^{l_\alpha + l_\beta} \sum_{m} C^{l_\alpha l_\beta \ell}_{\mu \nu m} \sum_c W^{(\ell, \kappa)}_{\alpha\beta, c}\, X^{(\kappa)}_{\ell m c}, \qquad \kappa = (l_\alpha + l_\beta + \ell) \bmod 2.
\]
Here $\mu$ and $\nu$ are the orbitals of shells $\alpha$ and $\beta$, $C$ denotes the Clebsch--Gordan (CG) coefficients (real-basis Wigner $3j$ symbols multiplied by $\sqrt{2\ell+1}$), $X^{(0)}$ and $X^{(1)}$ are the natural and pseudo channels, respectively, and $W$ gives the weights for each shell pair.
Intersite and on-site blocks use separate weights, $W^\mathrm{off}$ and $W^\mathrm{on}$.
Intersite blocks are averaged with the transposed block of the reverse pair and attenuated with distance:
\[
\Delta H_{\mathrm{avg},ij}(\mathbf{T}) = \tfrac{1}{2}\, t_{ij} \left( B_{i \to j}(\mathbf{T}) + B_{j \to i}(-\mathbf{T})^{\top} \right), \qquad t_{ij} = \left[ 1 - \left( \frac{r_{ij}}{R_i + R_j} \right)^2 \right]^2.
\]
On-site blocks are assembled from the atom's own features, fed only to the natural channels through a linear transformation $W_{\mathrm{lift}}$, and a sum of the pair features over the directed pairs $i\to j$ starting at atom $i$:
\[
\begin{aligned}
X^{(0)}_i &= W_{\mathrm{lift}}\, \tilde{x}_i + k_i \sum_{j,\mathbf{T}} t_{ij}\, X^{(0)}_{i\to j}(\mathbf{T}), \\
X^{(1)}_i &= k_i \sum_{j,\mathbf{T}} t_{ij}\, X^{(1)}_{i\to j}(\mathbf{T}), \\
k_i &= \Big( 1 + \sum_{j,\mathbf{T}} t_{ij}^2 \Big)^{-1/2}.
\end{aligned}
\]
We symmetrize each on-site block as $\tfrac12(B+B^\top)$.
The blocks are expressed in the OpenMX real-orbital ordering as $TBT^\top$, where $T$ is the orthogonal transformation from the real spherical harmonic basis, and are placed in a common layout of up to 26 orbitals per element.
Matrix elements are given in hartree (Ha).

\begin{figure}[htbp]
\centering
\includegraphics[width=\textwidth]{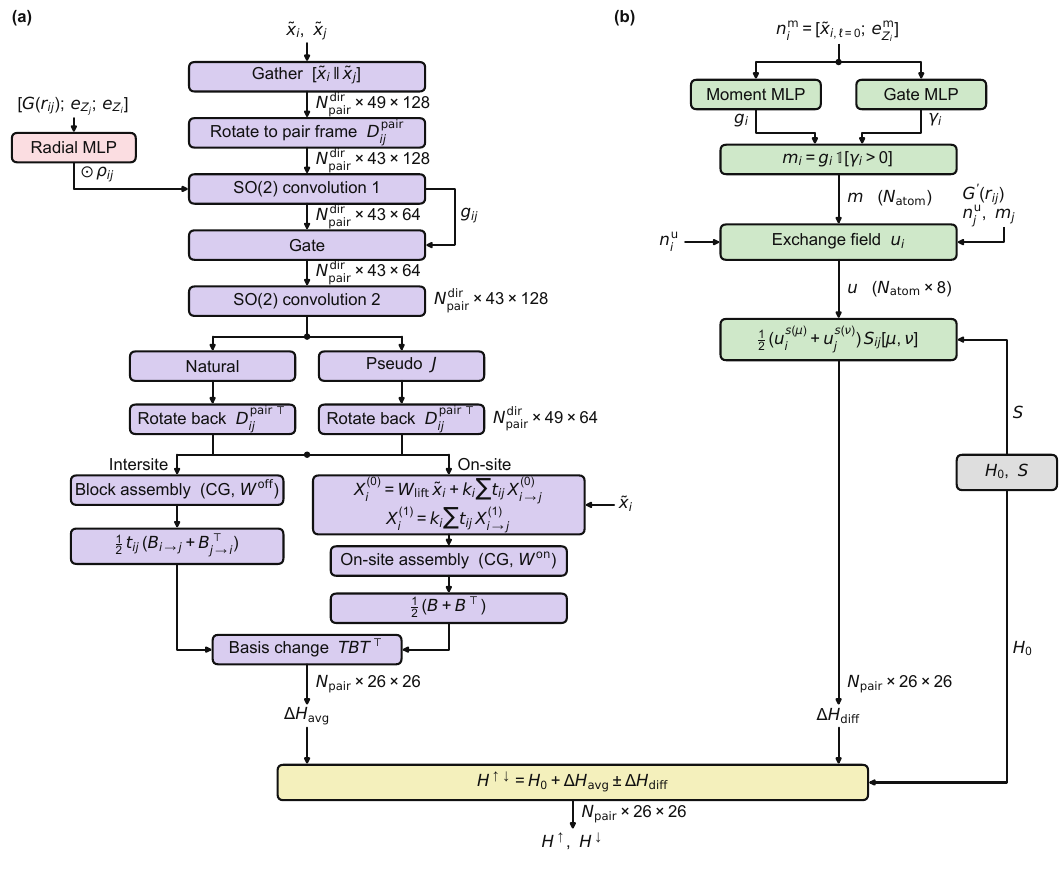}
\caption{Hamiltonian and spin output heads.
(a) $\Delta H_\mathrm{avg}$ output head.
For each pair with overlapping PAOs, the endpoint features are rotated into the pair frame.
Two SO(2) convolutions are applied, and orbital shell-pair blocks are assembled from natural and pseudo channels.
Intersite blocks are averaged with the reverse pair and attenuated with distance.
On-site blocks combine the atom's own features and a sum over neighboring pairs.
(b) Spin output head.
The $\ell=0$ features predict atomic magnetic moments.
A shell-wise effective exchange field $u$ combines with the overlap matrix $S$ to give $\Delta H_\mathrm{diff}$.
Addition to $H_0$ with the spin-averaged correction then gives $H^\uparrow$ and $H^\downarrow$. $N_\mathrm{pair}^\mathrm{dir}=2(N_\mathrm{pair}-N_\mathrm{atom})$ is the number of directed intersite pairs.}
\label{fig:2}
\end{figure}

\subsection*{Spin output head [Fig.~\ref{fig:2}(b)]}

We concatenate the $\ell=0$ features with 16-dimensional element embeddings as $n^\mathrm{m}_i=[\tilde{x}_{i,\ell=0};\,e^\mathrm{m}_{Z_i}]$ for the magnetic moment and $n^\mathrm{u}_i=[\tilde{x}_{i,\ell=0};\,e^\mathrm{u}_{Z_i}]$ for the exchange field, where $e^\mathrm{m}$ and $e^\mathrm{u}$ are separate embeddings.
Separate MLPs predict from $n^\mathrm{m}_i$ a signed value $g_i$ and a logit $\gamma_i$ indicating whether a moment is present.
The magnetic moment is $m_i=g_i\,\mathds{1}[\gamma_i>0]$ ($\mu_\mathrm{B}$).
The effective exchange field is defined for each of the 8 shells (3 s, 2 p, 2 d, and 1 f) of the 26-orbital layout common to all elements as
\[
\begin{aligned}
u_i &= 10^{-3} \Bigl\{ m_i \left( \zeta_{Z_i} + f_{\mathrm{own}}(n^\mathrm{u}_i) \right) \\
 &\qquad + \sum_{j\in\mathcal{N}_i} \phi\!\left( G'(r_{ij}),\ n^\mathrm{u}_i,\ n^\mathrm{u}_j \right) \left[ 1 - (r_{ij}/6\ \text{\AA{}})^2 \right]^2 m_j \Bigr\} \ \mathrm{Ha}.
\end{aligned}
\]
Here $\zeta_Z$ is an element-specific coefficient, $f_{\mathrm{own}}$ and $\phi$ are MLPs, and $G'$ comprises 32 Gaussian basis functions centered from 0 to 6 \AA{}.
$\mathcal{N}_i$ is the set of atoms, including periodic images, whose PAOs overlap with those of atom $i$ and that lie within 6 \AA{} of it.
The spin difference is proportional to the overlap matrix:
\[
\Delta H_{\mathrm{diff},ij}[\mu, \nu] = \tfrac{1}{2} \left( u_i^{s(\mu)} + u_j^{s(\nu)} \right) S_{ij}[\mu, \nu].
\]
Here $s(\mu)$ is the shell of orbital $\mu$.
With no constant term, the spin difference is linear in the signed magnetic moments.
Reversing all moments interchanges $H^\uparrow$ and $H^\downarrow$, and zero moments give exactly zero spin difference.

\subsection*{Calculation of \texorpdfstring{$H_0$}{H0} and the overlap matrix}

We obtain $H_0$ and $S$ with the same numerical integration scheme as OpenMX 4.0, from two-center integrals on the radial grids of the PAOs and pseudopotentials and three-center sums for the nonlocal projectors and the projector expansion of the neutral-atom potential.

\subsection*{Notation in Fig.~\ref{M-fig:1} of the main text}

The atomic features have shape $N_\mathrm{atom}\times(L+1)^2\times C$, with $L=6$, $C=64$, and $N_\mathrm{atom}$ the number of atoms.
The matrices contain $26\times26$ blocks per pair and have shape $N_\mathrm{pair}\times26\times26$, where $N_\mathrm{pair}$ counts each atom pair with overlapping PAOs once, plus each atom paired with itself.
In the band structure and density of states in Fig.~\ref{M-fig:1}(a) of the main text, blue and orange denote spin-up and spin-down, respectively; the solid line marks the d-band center, and dashed lines mark the chemical potential $\mu_\mathrm{e}$.

\FloatBarrier

\section{Validation errors after pretraining}
\label{sec:s4}

To check whether the unified model learned both EFS and the Hamiltonian matrix elements during pretraining, Table~\ref{tab:4} compares its validation errors after pretraining with those of the models pretrained on EFS alone and on $\Delta H$ alone.

\begin{table}[htbp]
\centering\small
\setlength{\tabcolsep}{3pt}
\renewcommand{\arraystretch}{1.15}
\renewcommand{\thetable}{S4}
\caption{Validation errors after pretraining (100 epochs).
EFS errors are evaluated on the MatPES validation set, and $\Delta H$ errors are evaluated against the teacher (Uni-HamGNN) labels on 128 structures sampled in the same stratified manner from the MatPES validation set, none of which were used for pretraining.}
\label{tab:4}
\begin{tabular}{@{}p{.26\linewidth}*{5}{c}@{}}
\toprule
\textbf{Model} & \textbf{$E$ (meV/atom)} & \textbf{$F$ (meV/\AA{})} & \textbf{Stress (GPa)} & \textbf{\shortstack{On-site $\Delta H$\\(meV per\\matrix element)}} & \textbf{\shortstack{Intersite $\Delta H$\\(meV per\\matrix element)}} \\
\midrule
Joint (CatHamIP before fine-tuning) & 19.83 & 95.38 & 0.493 & 16.69 & 6.80 \\
EFS only & 19.67 & 95.32 & 0.498 & --- & --- \\
$\Delta H$ only & --- & --- & --- & 13.24 & 5.41 \\
\bottomrule
\end{tabular}
\end{table}

\FloatBarrier

\section{Fine-tuning details and test-set errors}
\label{sec:s5}

For the unified model with EFS-only pretraining, the learning rate of the Hamiltonian output head added during fine-tuning was $10^{-3}$.
The unified model with no pretraining was trained from random initialization with a peak learning rate of $10^{-3}$ for all parameters.
Comparisons among the unified models in the main text therefore reflect differences in the overall training procedure, including these learning rates, rather than in the pretraining alone.

For the auxiliary loss $L_\mathrm{aux}$, at each update we sampled at most one periodic structure and at most one molecule uniformly from the minibatch and averaged over the sampled structures with $p>0$ at the $\Gamma$ point.
No gradient was propagated through $X$.

Table~\ref{tab:5a} gives the MAEs of CatHamIP and the comparison models on the test set.

\begin{table}[htbp]
\centering\small
\setlength{\tabcolsep}{3pt}
\renewcommand{\arraystretch}{1.15}
\renewcommand{\thetable}{S5(a)}
\caption{Prediction errors (MAEs) of CatHamIP and the comparison models on the test set (270 structures).
$H$ denotes Hamiltonian matrix elements, and a dash indicates a quantity that a model does not predict.
The model before fine-tuning lacks the spin output head added at fine-tuning, so its magnetic moment error is evaluated with moments set to 0.
Band energies were compared after aligning the energy origin of each structure, common to both spins (Sec.~\ref{M-sec:eval} of the main text).
Where a row label lists two items separated by a slash, the entries give the corresponding values in the same order.}
\label{tab:5a}
\begin{tabular}{@{}p{.25\linewidth}*{6}{c}@{}}
\toprule
\textbf{Metric} & \textbf{CatHamIP} & \textbf{\shortstack{EFS-only\\pretraining}} & \textbf{\shortstack{No\\pretraining}} & \textbf{\shortstack{Standalone\\MLIP}} & \textbf{\shortstack{Standalone\\Hamiltonian\\model}} & \textbf{\shortstack{Before\\fine-tuning}} \\
\midrule
Pretraining targets & EFS and $H$ & EFS & --- & EFS & $H$ & EFS and $H$ \\
Fine-tuning targets & EFS and $H$ & EFS and $H$ & EFS and $H$ & EFS & $H$ & --- \\
Energy, bulk/surface (meV/atom) & 34.3/13.8 & 35.3/12.0 & 203.2/31.4 & 34.8/10.6 & --- & 213.2/268.8 \\
Forces, bulk/surface (meV/\AA{}) & 68.1/46.6 & 71.4/44.7 & 202.8/60.3 & 67.9/41.7 & --- & 132.3/81.4 \\
Bulk stress (GPa) & 0.39 & 0.41 & 1.21 & 0.42 & --- & 0.93 \\
$E_\mathrm{ads}$ (eV, 139 reactions) & 0.103 & 0.096 & 0.270 & 0.088 & --- & 0.183 \\
$\Delta H$, intersite/on-site (meV per matrix element) & 4.50/10.5 & 7.33/19.1 & 6.07/16.8 & --- & 4.51/12.4 & 6.60/30.2 \\
Magnetic moment ($\mu_\mathrm{B}$/atom) & 0.0685 & 0.0663 & 0.0698 & --- & 0.0789 & 0.3750 \\
Band energies, all (eV, 269 structures) & 0.116 & 0.231 & 0.184 & --- & 0.115 & 0.347 \\
Band energies, bulk/surface (eV, 99/170 structures) & 0.347/0.083 & 1.054/0.114 & 0.840/0.091 & --- & 0.332/0.084 & 0.539/0.320 \\
Surface d-band center (eV) & 0.055 & 0.111 & 0.065 & --- & 0.068 & 0.189 \\
\bottomrule
\end{tabular}
\end{table}

Table~\ref{tab:5} compares CatHamIP with the standalone models in more detail.

\begin{table}[htbp]
\centering\small
\setlength{\tabcolsep}{3pt}
\renewcommand{\arraystretch}{1.15}
\renewcommand{\thetable}{S5(b)}
\caption{MAEs of CatHamIP and the standalone models on the test set and external datasets.
Section~\ref{M-sec:training} of the main text gives the training conditions of the standalone models.
Where a row label lists two items separated by a slash, the entries give the corresponding values in the same order, as in Table~\ref{tab:5a}.}
\label{tab:5}
\begin{tabular}{@{}p{.46\linewidth}*{3}{c}@{}}
\toprule
\textbf{Metric} & \textbf{CatHamIP} & \textbf{Standalone model} & \textbf{\shortstack{Standalone\\model MAE}} \\
\midrule
Energy, bulk/surface (meV/atom) & 34.28/13.78 & MLIP & 34.77/10.60 \\
Forces, bulk/surface (meV/\AA{}) & 68.11/46.57 & MLIP & 67.91/41.70 \\
Bulk stress (GPa) & 0.3934 & MLIP & 0.4157 \\
$E_\mathrm{ads}$, test set (eV, 139 reactions) & 0.1029 & MLIP & 0.0880 \\
$E_\mathrm{ads}$, FCC5-Ads/AlloyMix-Ads (eV, 120/133 reactions) & 0.0862/0.1694 & MLIP & 0.0981/0.1433 \\
Band energies, all (eV) & 0.1159 & Hamiltonian & 0.1147 \\
Band energies, bulk/surface (eV) & 0.3469/0.0832 & Hamiltonian & 0.3316/0.0839 \\
Surface d-band center (eV) & 0.0549 & Hamiltonian & 0.0680 \\
$\Delta H$, intersite/on-site (meV per matrix element) & 4.497/10.548 & Hamiltonian & 4.508/12.387 \\
Spin-difference $\Delta H$ (meV per matrix element) & 0.548 & Hamiltonian & 0.564 \\
Magnetic moment ($\mu_\mathrm{B}$/atom) & 0.0685 & Hamiltonian & 0.0789 \\
Magnetic surfaces, spin-up/spin-down d-band center (eV, 66 structures) & 0.0697/0.0609 & Hamiltonian & 0.0858/0.0769 \\
Magnetic surfaces, exchange splitting (eV) & 0.0374 & Hamiltonian & 0.0530 \\
Magnetic surfaces, magnetic moment ($\mu_\mathrm{B}$/atom) & 0.1411 & Hamiltonian & 0.1562 \\
\bottomrule
\end{tabular}
\end{table}

Sharing one network gives CatHamIP 42.3\% fewer parameters than the 2 standalone models combined [Table~\ref{tab:3}].

For surface band energies and d-band centers, the unified model with no pretraining had smaller MAEs than the unified model with EFS-only pretraining (Table~\ref{tab:5a}).

\begin{figure}[htbp]
\centering
\includegraphics{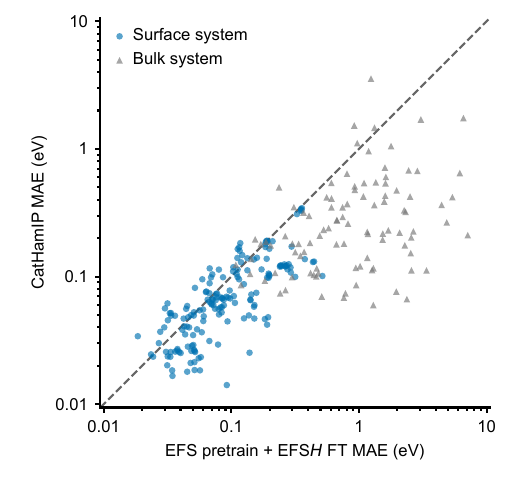}
\caption{Per-structure band energy MAEs on the test set (269 structures) for the unified model with EFS-only pretraining (horizontal axis) and CatHamIP (vertical axis), calculated as in Fig.~\ref{M-fig:3}(a) of the main text.
Points below the dashed line are structures for which CatHamIP has the smaller error.}
\label{fig:bands}
\end{figure}

In per-structure band energy MAEs on the test set, CatHamIP had smaller errors than the unified model with EFS-only pretraining on 216 of the 269 structures (Fig.~\ref{fig:bands}).

In the main text, the d-band centers of the test set are those of the metal atoms in the outermost layer.
Table~\ref{tab:5c} compares them with the d-band centers of the metal atoms in the top two layers and in all layers of the slab (4 or 6 layers) for CatHamIP and the unified model with EFS-only pretraining.
The layers were identified by sorting the metal atoms by height along the surface normal and dividing them equally into the number of layers of the slab.
For several layers, the d-band center was obtained from the sum of the d PDOS of all their atoms, with the same energy range, $k$-point mesh, and reduced basis as in the main text.
CatHamIP had smaller MAEs than the unified model with EFS-only pretraining for all three choices.
For every single layer counted from the top (layers 5 and 6 exist only in the 98 six-layer slabs), the MAEs were 0.055--0.076~eV for CatHamIP and 0.111--0.134~eV for the unified model with EFS-only pretraining.
The DFT d-band center itself differed from the outermost-layer value by 0.22~eV (top two layers) and 0.16~eV (all layers) on average, so the d-band center of a slab depends on which layers are included.

\begin{table}[htbp]
\centering\small
\setlength{\tabcolsep}{6pt}
\renewcommand{\arraystretch}{1.15}
\renewcommand{\thetable}{S5(c)}
\caption{d-band center MAEs (eV) on the test set (170 surface structures) for different choices of the metal atoms.
The last column is the mean absolute difference between the DFT d-band center and the DFT outermost-layer value for the same structure.}
\label{tab:5c}
\begin{tabular}{@{}l*{3}{c}@{}}
\toprule
\textbf{Metal atoms} & \textbf{CatHamIP} & \textbf{EFS-only pretraining} & \textbf{DFT, difference from outermost layer} \\
\midrule
Outermost layer & 0.055 & 0.111 & --- \\
Top two layers & 0.045 & 0.098 & 0.22 \\
All layers & 0.034 & 0.092 & 0.16 \\
\bottomrule
\end{tabular}
\end{table}

\FloatBarrier

\section{Bulk properties}
\label{sec:s6}

\begin{figure}[htbp]
\centering
\includegraphics[width=\textwidth]{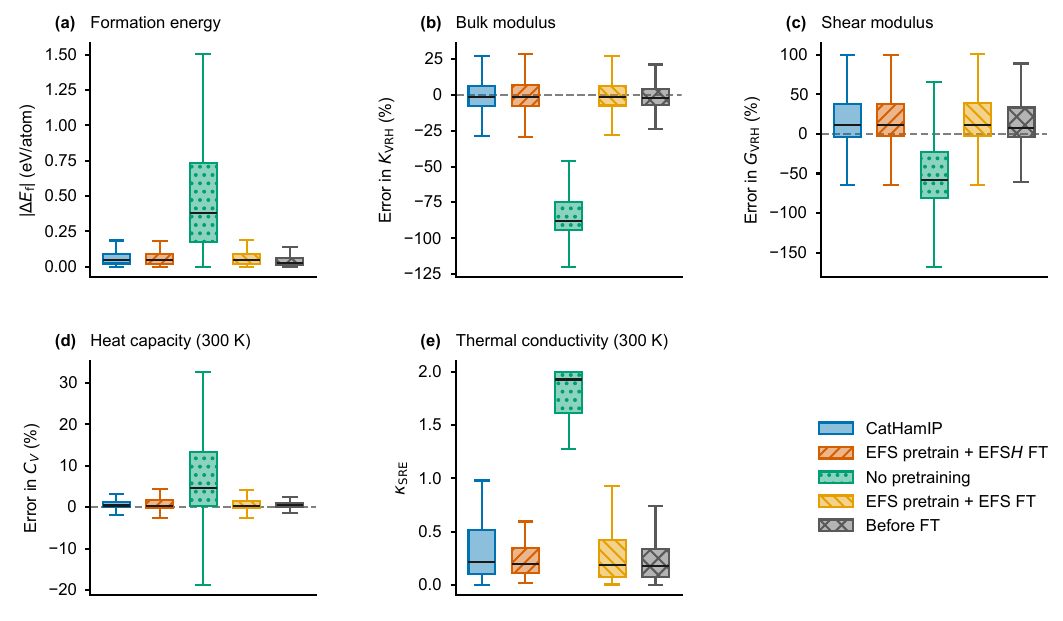}
\caption{Distribution of per-material errors on the bulk property benchmarks.
(a) Absolute formation energy errors.
(b), (c) Bulk and shear modulus errors [Voigt--Reuss--Hill (VRH) averages], respectively, as percentages of the reference values.
(d) Constant-volume heat capacity errors at 300 K, also as percentages of the reference values.
(e) Symmetric relative error $\kappa_\mathrm{SRE}=2|\kappa-\kappa_\mathrm{ref}|/(\kappa+\kappa_\mathrm{ref})$ in lattice thermal conductivity at 300 K, with 2 assigned to crystals whose thermal conductivity could not be obtained \cite{pota2026kappa}.
Blue (no hatching) denotes CatHamIP, orange (diagonal hatching) the unified model with EFS-only pretraining, green (dots) the unified model with no pretraining, yellow (reverse diagonal hatching) the standalone MLIP, and gray (crosshatching) the model before fine-tuning.
Boxes show the interquartile range and median, and whiskers extend to the most extreme values within 1.5 times the interquartile range from the box edges; outliers are not shown.
Each benchmark supplies its own DFT reference (VASP PBE).}
\label{fig:3}
\end{figure}

To check the accuracy of bulk properties after fine-tuning centered on surfaces and adsorbates, we evaluated the models on bulk property benchmarks (formation energy, elastic moduli, heat capacity, and lattice thermal conductivity) \cite{liu2026matcalc,riebesell2025discovery,pota2026kappa} (Fig.~\ref{fig:3} and Table~\ref{tab:6}).
The CatHamIP MAEs were 0.075 eV/atom for formation energy and 15.0 and 14.9 GPa for bulk and shear moduli, with a thermal conductivity metric $\kappa_\mathrm{SRME}$ of 0.50.
The differences from the unified model with EFS-only pretraining and from the standalone MLIP were small.
Compared with the model before fine-tuning, the errors were larger except for the shear modulus.
The unified model with no pretraining had larger errors than the four pretrained models for all properties, and its lattice thermal conductivity could not be obtained because of imaginary frequencies for 33 of 103 crystals, compared with 3 for CatHamIP.
The unified model with no pretraining learned bulk structures only from the 800 structures calculated with our DFT.
The reference values are from VASP PBE, whose DFT settings differ from those of our DFT used to fine-tune CatHamIP.

\begin{table}[htbp]
\centering\small
\setlength{\tabcolsep}{3pt}
\renewcommand{\arraystretch}{1.15}
\renewcommand{\thetable}{S6}
\caption{Bulk property benchmarks with VASP PBE references.
Parentheses give the number of materials for which values were obtained out of the total number of materials.
$\kappa_\mathrm{SRME}$ is the symmetric relative mean error used by Matbench Discovery \cite{pota2026kappa}, calculated from mode-resolved contributions; it differs from $\kappa_\mathrm{SRE}$ in Fig.~\ref{fig:3}(e).
Following the evaluation rule, crystals whose thermal conductivity could not be obtained were assigned an error of 2.
The unified model with no pretraining was trained on the same 2523 structures as CatHamIP. ``Before fine-tuning'' denotes the model at the end of pretraining.}
\label{tab:6}
\begin{tabular}{@{}p{.21\linewidth}*{5}{c}@{}}
\toprule
\textbf{Metric} & \textbf{CatHamIP} & \textbf{\shortstack{EFS-only\\pretraining}} & \textbf{\shortstack{No\\pretraining}} & \textbf{\shortstack{Standalone\\MLIP}} & \textbf{\shortstack{Before\\fine-tuning}} \\
\midrule
Formation energy MAE (eV/atom) & 0.0751 (958/972) & 0.0748 (961/972) & 0.5474 (932/972) & 0.0728 (960/972) & 0.0603 (958/972) \\
Bulk modulus MAE (GPa) & 14.98 (3950/3953) & 14.64 (3945/3953) & 99.12 (3905/3953) & 14.61 (3949/3953) & 13.33 (3950/3953) \\
Shear modulus MAE (GPa) & 14.93 (3950/3953) & 14.50 (3945/3953) & 36.82 (3905/3953) & 16.77 (3949/3953) & 18.66 (3950/3953) \\
Heat capacity MAE at 300~K (J/(mol~K)) & 4.442 (1170/1170) & 5.140 (1170/1170) & 46.676 (1164/1170) & 5.090 (1170/1170) & 3.973 (1169/1170) \\
$\kappa_\mathrm{SRME}$ & 0.4989 (100/103) & 0.4750 (102/103) & 1.8007 (70/103) & 0.4747 (103/103) & 0.4341 (99/103) \\
Materials with negative predicted bulk modulus & 2 & 1 & 121 & 2 & 2 \\
Materials with negative predicted shear modulus & 43 & 61 & 103 & 61 & 58 \\
\bottomrule
\end{tabular}
\end{table}

We used the MatCalc benchmarks \cite{liu2026matcalc}.
For formation energy, the structures and references were the WBM (Wang--Botti--Marques) compounds \cite{wang2021wbm,riebesell2025discovery}.
For elastic moduli, they were binary systems from the Materials Project \cite{jain2013materialsproject,dejong2015elastic}.
For heat capacity, they were entries from Alexandria \cite{cavignac2026alexandria,loew2025phonons}.
For lattice thermal conductivity, they were crystals from PhononDB \cite{togo2015thermal,seko2015kappa}, evaluated against the 300 K values released by Matbench Discovery \cite{pota2026kappa}.

\FloatBarrier

\section{External adsorption benchmarks (\nc{FCC5-Ads} and \nc{AlloyMix-Ads}) and the \nc{d}-band center relationship}
\label{sec:s7}

This section gives the structures of the external datasets evaluated in Secs.~\ref{M-sec:external} and \ref{M-sec:dband} of the main text and details of the relationship between the d-band center and adsorption energy.

\subsection*{Structures used for evaluation}

AlloyMix-Ads consists of 133 reactions from the relaxed systems in AQCat25 that meet all of the following conditions \cite{allam2026aqcat25}: (1) the clean surface contains at most 80 atoms, all transition metals, and was calculated with spin polarization; (2) the adsorbate is H*, C*, N*, O*, NO*, CO*, OH*, CH*, or NH*; (3) no adsorbate dissociation, desorption, subsurface incorporation, or substantial surface reconstruction occurs, and the force convergence criterion is met; (4) our DFT gives an SCF-converged solution, and no metal atom more than 2.5~\AA{} from the adsorbate changes its magnetic moment by 0.5~$\mu_\mathrm{B}$ or more between the clean and adsorbed surfaces (excluding atoms below 0.5~$\mu_\mathrm{B}$ on both surfaces and treating a global spin flip of the slab as the same state); and (5) the maximum force on an unconstrained atom is 5 eV/\AA{} or less.
FCC5-Ads comprises the 120 adsorption reactions of H*, O*, OH*, and CO* on the (100) and (111) surfaces of Cu, Pd, Pt, Ag, and Au used for SevenNet-Omni validation \cite{kim2026sevennetomni,kim2025sevennetdata}.
For both benchmarks, we held the structures of the original datasets fixed and performed single-point DFT calculations with the same settings as for the fine-tuning data.

\subsection*{d-band center and adsorption energy in the data of Andersen \textit{et~al.}}

For Fig.~\ref{M-fig:5} of the main text, we used 1046 data points for the six adsorbates [Table~\ref{tab:7}] reported by Andersen \textit{et~al.}~\cite{andersen2019beyond}.
The surfaces comprise the fcc(211), (111), (100), and (110) facets of 9 pure metals (Ag, Au, Cu, Ir, Ni, Pd, Pt, Rh, and Ru), the (211) facets of 4 single-atom alloys in which one step atom was replaced by another metal (Ag@Cu, Au@Ni, Pd@Ir, and Pt@Rh), and the (211) facets of 4 AB alloys (AgAu, AgPd, IrRu, and PtRh).

\begin{table}[htbp]
\centering\small
\setlength{\tabcolsep}{3pt}
\renewcommand{\arraystretch}{1.15}
\renewcommand{\thetable}{S7(a)}
\caption{Number of data points by surface type in the dataset of Andersen \textit{et~al.} and gas-phase references for adsorption energies.}
\label{tab:7}
\begin{tabular}{@{}l c *{6}{c}l@{}}
\toprule
\textbf{Adsorbate} & \textbf{\shortstack{Data\\points}} & \textbf{\shortstack{Pure metal\\(211)}} & \textbf{\shortstack{Single-atom\\alloy (211)}} & \textbf{\shortstack{AB alloy\\(211)}} & \textbf{\shortstack{Pure metal\\(111)}} & \textbf{\shortstack{Pure metal\\(100)}} & \textbf{\shortstack{Pure metal\\(110)}} & \textbf{\shortstack{Gas-phase\\reference}} \\
\midrule
C* & 140 & 44 & 36 & 33 & 9 & 9 & 9 & CH$_{4}$ $-$ 2H$_{2}$ \\
CH* & 159 & 50 & 38 & 44 & 9 & 9 & 9 & CH$_{4}$ $-$ $\tfrac32$H$_{2}$ \\
CO* & 220 & 80 & 66 & 47 & 9 & 9 & 9 & CH$_{4}$ $+$ H$_{2}$O $-$ 3H$_{2}$ \\
H* & 134 & 45 & 35 & 27 & 9 & 9 & 9 & $\tfrac12$H$_{2}$ \\
O* & 143 & 44 & 35 & 37 & 9 & 9 & 9 & H$_{2}$O $-$ H$_{2}$ \\
OH* & 250 & 81 & 71 & 71 & 9 & 9 & 9 & H$_{2}$O $-$ $\tfrac12$H$_{2}$ \\
\bottomrule
\end{tabular}
\end{table}

For each adsorbate, we performed linear least-squares regression of the adsorption energy on the d-band center with an intercept, separately for the literature values and for CatHamIP, and compared the slopes and $R^2$ (Table~\ref{tab:7b}).

\begin{table}[htbp]
\centering\small
\setlength{\tabcolsep}{6pt}
\renewcommand{\arraystretch}{1.15}
\renewcommand{\thetable}{S7(b)}
\caption{Slopes, intercepts, and coefficients of determination $R^2$ of the least-squares lines in Fig.~\ref{M-fig:5} of the main text (adsorption energy vs d-band center).}
\label{tab:7b}
\begin{tabular}{@{}l c l c c c@{}}
\toprule
\textbf{Adsorbate} & \textbf{Data points} & \textbf{Method} & \textbf{Slope} & \textbf{Intercept (eV)} & \textbf{$R^2$} \\
\midrule
C* & 140 & Literature (BEEF-vdW) & $-1.60$ & $-0.64$ & 0.85 \\
 & & CatHamIP & $-1.70$ & $-1.21$ & 0.80 \\
CH* & 159 & Literature (BEEF-vdW) & $-1.30$ & $-0.81$ & 0.81 \\
 & & CatHamIP & $-1.38$ & $-1.37$ & 0.77 \\
CO* & 220 & Literature (BEEF-vdW) & $-0.70$ & $-0.09$ & 0.77 \\
 & & CatHamIP & $-0.88$ & 0.01 & 0.77 \\
H* & 134 & Literature (BEEF-vdW) & $-0.33$ & $-0.77$ & 0.85 \\
 & & CatHamIP & $-0.35$ & $-1.16$ & 0.78 \\
O* & 143 & Literature (BEEF-vdW) & $-0.81$ & $-0.60$ & 0.68 \\
 & & CatHamIP & $-0.86$ & $-0.75$ & 0.62 \\
OH* & 250 & Literature (BEEF-vdW) & $-0.30$ & $-0.22$ & 0.33 \\
 & & CatHamIP & $-0.32$ & $-0.36$ & 0.31 \\
\bottomrule
\end{tabular}
\end{table}

\subsection*{Comparison of literature values with our DFT}

\begin{figure}[htbp]
\centering
\includegraphics[width=\textwidth]{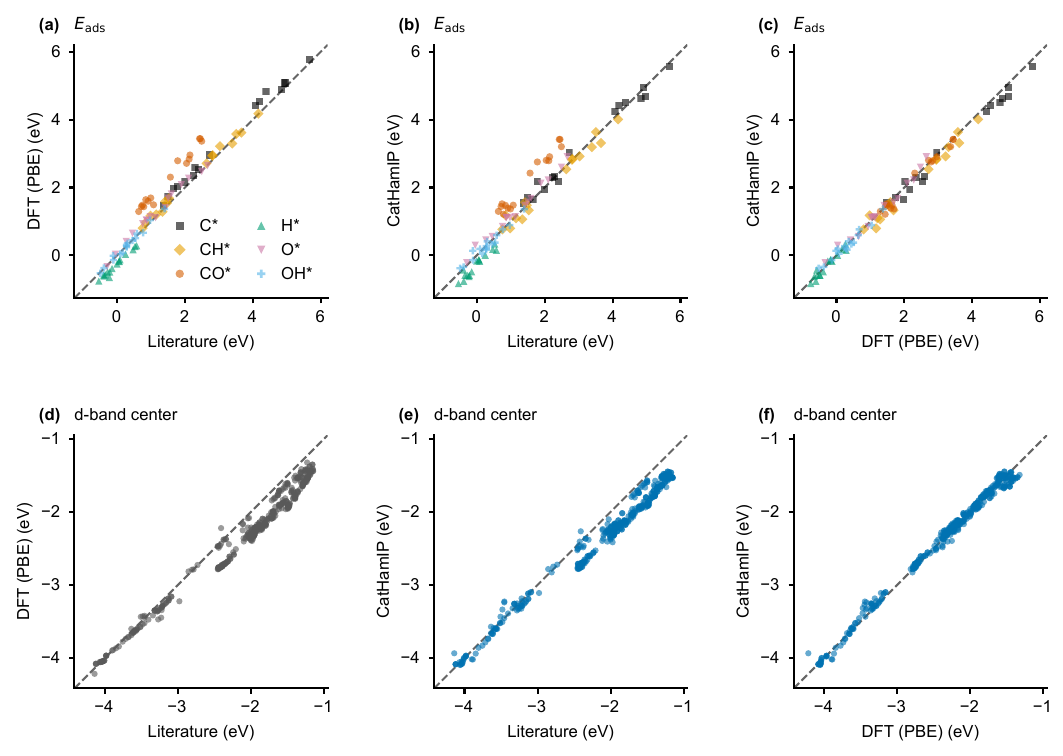}
\caption{Comparison of literature values (BEEF-vdW), our DFT (PBE), and CatHamIP for the structures of Andersen \textit{et~al.} (a)--(c) Adsorption energies $E_\mathrm{ads}$ of the 6 adsorbates for 16 structures each [gas-phase references in Table~\ref{tab:7}].
(d)--(f) d-band centers relative to the chemical potential $\mu_\mathrm{e}$ at 388 sites on 44 clean surfaces.
``Literature'' on the axes denotes the literature values (BEEF-vdW).
Table~\ref{tab:7c} gives the MAE and mean difference for each pair.}
\label{fig:4}
\end{figure}

To investigate the adsorbate-specific offsets in Fig.~\ref{M-fig:5} of the main text, we performed single-point DFT (PBE) calculations on a subset of the structures of Andersen \textit{et~al.} under the same conditions as the fine-tuning data and compared them with literature values (BEEF-vdW) and CatHamIP [Fig.~\ref{fig:4} and Table~\ref{tab:7c}].
We used the same coordinates as for CatHamIP, namely the adsorbed and clean surfaces relaxed in the original work and gas-phase molecules in a cell with side length 20 \AA{}.
The targets were the adsorption energies of the 6 adsorbates for 16 structures each and d-band centers for 388 sites on 44 clean surfaces.
The 16 structures of each adsorbate are on the same surfaces: the (211) facets of 9 pure metals [Ni, Pd, Pt, Cu, Ag, Au, Ir, Rh, and Ru; 2 sites on Pt(211)], Cu(111), Ag(100), Au(110), and the (211) facets of Ag@Cu, AgPd, and PtRh.
Adsorption sites were the same across adsorbates where the original data allowed, and the CO* structures include top, bridge, and hollow sites.
We obtained d-band centers by processing the DFT Hamiltonian and overlap matrices in the same way as for CatHamIP.
Thus, for the d-band centers, differences between our DFT and CatHamIP reflect only differences in the Hamiltonian matrices themselves.

Table~\ref{tab:7c} summarizes the comparison, and the main text discusses CO*, H*, and O*.
The offsets of the adsorption energies from the literature varied with structure (Fig.~\ref{fig:4}).
For CO*, they ranged from +0.42 eV on Ni(211) to +1.01 eV on Ag(211) for our DFT and from +0.38 eV on Pd(211) to +0.99 eV on Ag(211) for CatHamIP; for both, the offsets were largest on Ag(211), Cu(211), and Au(211).
For H*, they ranged from $-0.42$ eV on Ni(211) to $-0.18$ eV on Ru(211) for our DFT and from $-0.42$ eV on Ag(100) to $-0.03$ eV on Ru(211) for CatHamIP.
For C* and CH*, our DFT and CatHamIP differed by larger MAEs of 0.20 and 0.17 eV.
The mean CatHamIP errors relative to our DFT ($-0.16$ and $-0.14$~eV) were opposite in sign to the offsets due to the DFT settings ($+0.21$ and $+0.08$~eV) and partly canceled them.
As a result, the mean differences between CatHamIP and the literature values ($+0.05$ and $-0.06$~eV) were small [Table~\ref{tab:7c}].

\begin{table}[htbp]
\centering\small
\setlength{\tabcolsep}{6pt}
\renewcommand{\arraystretch}{1.15}
\renewcommand{\thetable}{S7(c)}
\caption{MAEs and mean differences (eV) for each pair in Fig.~\ref{fig:4}.
Each entry gives the MAE, with the mean difference in parentheses; for A $\rightarrow$ B, the mean difference is B $-$ A.
Rows for adsorbates give adsorption energies.
$N$ is the number of structures for adsorbates and the number of sites for the d-band center.}
\label{tab:7c}
\begin{tabular}{@{}l c c c c@{}}
\toprule
\textbf{Quantity} & \textbf{$N$} & \textbf{Literature $\rightarrow$ our DFT} & \textbf{Literature $\rightarrow$ CatHamIP} & \textbf{Our DFT $\rightarrow$ CatHamIP} \\
\midrule
C* & 16 & 0.21 (+0.21) & 0.16 (+0.05) & 0.20 ($-$0.16) \\
CH* & 16 & 0.10 (+0.08) & 0.14 ($-$0.06) & 0.17 ($-$0.14) \\
CO* & 16 & 0.76 (+0.76) & 0.70 (+0.70) & 0.09 ($-$0.06) \\
H* & 16 & 0.25 ($-$0.25) & 0.27 ($-$0.27) & 0.07 ($-$0.02) \\
O* & 16 & 0.12 (+0.11) & 0.15 (+0.15) & 0.10 (+0.04) \\
OH* & 16 & 0.05 ($-$0.01) & 0.08 ($-$0.01) & 0.08 (0.00) \\
d-band center & 388 & 0.24 ($-$0.24) & 0.24 ($-$0.23) & 0.05 (+0.01) \\
\bottomrule
\end{tabular}
\end{table}

\FloatBarrier

\section{Reaction path for \texorpdfstring{H$_2$}{H2} dissociative adsorption on \nc{Cu(111)}}
\label{sec:s8}

This section gives the values at the IS, TS, and FS and details of the electronic structure along the reaction path in Sec.~\ref{M-sec:h2} of the main text.

\subsection*{Energies and electronic structure at the IS, TS, and FS}

Table~\ref{tab:8} gives the energies, activation energies, and electronic structure values at the IS, TS, and FS.
The DFT values are single-point calculations for the structures obtained by NEB with CatHamIP.
The IS, TS, and FS were characterized by the number of negative eigenvalues of the mass-weighted Hessian, obtained by central differences of the forces on the unconstrained atoms (18 Cu and 2 H) with displacements of $\pm0.005$~\AA{}.

The $\sigma$ and $\sigma^*$ occupations were obtained as
\[
n_\pm=\sum_{\eta,\mathbf{k},n}w_{\mathbf{k}}\,f(\varepsilon_{n\mathbf{k}}^\eta)\,\frac{|v_\pm^\dagger S(\mathbf{k})\,c_{n\mathbf{k}}^\eta|^2}{v_\pm^\dagger S(\mathbf{k})\,v_\pm},\qquad v_\pm=e_A\pm e_B,
\]
where $e_A$ and $e_B$ are unit vectors that select the first s radial function of each H atom (the first of the two s functions of H6.0-s2p1; Table~\ref{tab:1}), $c_{n\mathbf{k}}^\eta$ are the eigenvectors normalized with $S(\mathbf{k})$, $f$ is the Fermi--Dirac distribution at 300~K, and $w_{\mathbf{k}}$ are the $k$-point weights; $n_+$ and $n_-$ are the $\sigma$ and $\sigma^*$ occupations.
Each occupation is the expected occupation of a normalized orbital and lies between 0 and 2.
Unlike Mulliken populations, these occupations do not partition electrons among atoms, so their sum is not the number of electrons on H and can exceed 2, as at the FS, where both combinations are largely occupied (Table~\ref{tab:8}).

\begin{table}[htbp]
\centering\small
\setlength{\tabcolsep}{3pt}
\renewcommand{\arraystretch}{1.15}
\renewcommand{\thetable}{S8}
\caption{Energies and electronic structure at the IS, TS, and FS for the dissociative adsorption of H$_2$ on Cu(111).
Energies are relative to the sum of the clean surface and gas-phase H$_2$.
Activation energies are the TS energy minus the sum of gas-phase H$_2$ and the clean surface, or minus the IS energy.
The $\sigma$ and $\sigma^*$ occupations are defined in the text above.
The $\sigma$ and $\sigma^*$ levels are the peak positions of the PDOS projected onto each orbital [Figs.~\ref{fig:h2si}(c)--\ref{fig:h2si}(f)], relative to the chemical potential $\mu_\mathrm{e}$; for $\sigma^*$ at the TS and FS, the largest peak below $\mu_\mathrm{e}$ is given.
The Cu d-band center is that of the outermost-layer Cu atom beneath H$_2$ in the IS (spins summed, relative to $\mu_\mathrm{e}$).
The numbers of negative Hessian eigenvalues were obtained for the CatHamIP structures (Sec.~\ref{M-sec:neb} of the main text).}
\label{tab:8}
\begin{tabular}{@{}p{.40\linewidth}l*{3}{c}@{}}
\toprule
\textbf{Quantity} & \textbf{Method} & \textbf{IS} & \textbf{TS} & \textbf{FS} \\
\midrule
Energy (eV) & DFT & $-0.109$ & 0.432 & $-0.487$ \\
 & CatHamIP & $-0.055$ & 0.417 & $-0.360$ \\
Activation energy relative to gas-phase H$_2$ and the clean surface (eV) & DFT & --- & 0.432 & --- \\
 & CatHamIP & --- & 0.417 & --- \\
Activation energy relative to the IS (eV) & DFT & --- & 0.541 & --- \\
 & CatHamIP & --- & 0.472 & --- \\
$\sigma$ occupation & DFT & 1.967 & 1.944 & 1.790 \\
 & CatHamIP & 1.969 & 1.921 & 1.818 \\
$\sigma^*$ occupation & DFT & 0.009 & 0.845 & 1.749 \\
 & CatHamIP & 0.009 & 0.997 & 1.771 \\
$\sigma$ level (eV) & DFT & $-6.40$ & $-9.45$ & $-7.45$ \\
 & CatHamIP & $-6.55$ & $-10.00$ & $-7.55$ \\
$\sigma^*$ level (eV) & DFT & 5.90 & $-4.65$ & $-6.25$ \\
 & CatHamIP & 5.85 & $-4.60$ & $-6.35$ \\
Cu d-band center (eV) & DFT & $-2.77$ & $-3.25$ & $-3.12$ \\
 & CatHamIP & $-2.87$ & $-3.06$ & $-2.98$ \\
Number of negative Hessian eigenvalues & CatHamIP & 0 & 1 & 0 \\
\bottomrule
\end{tabular}
\end{table}

\subsection*{Electronic structure along the path}

\begin{figure}[htbp]
\centering
\includegraphics[width=\textwidth]{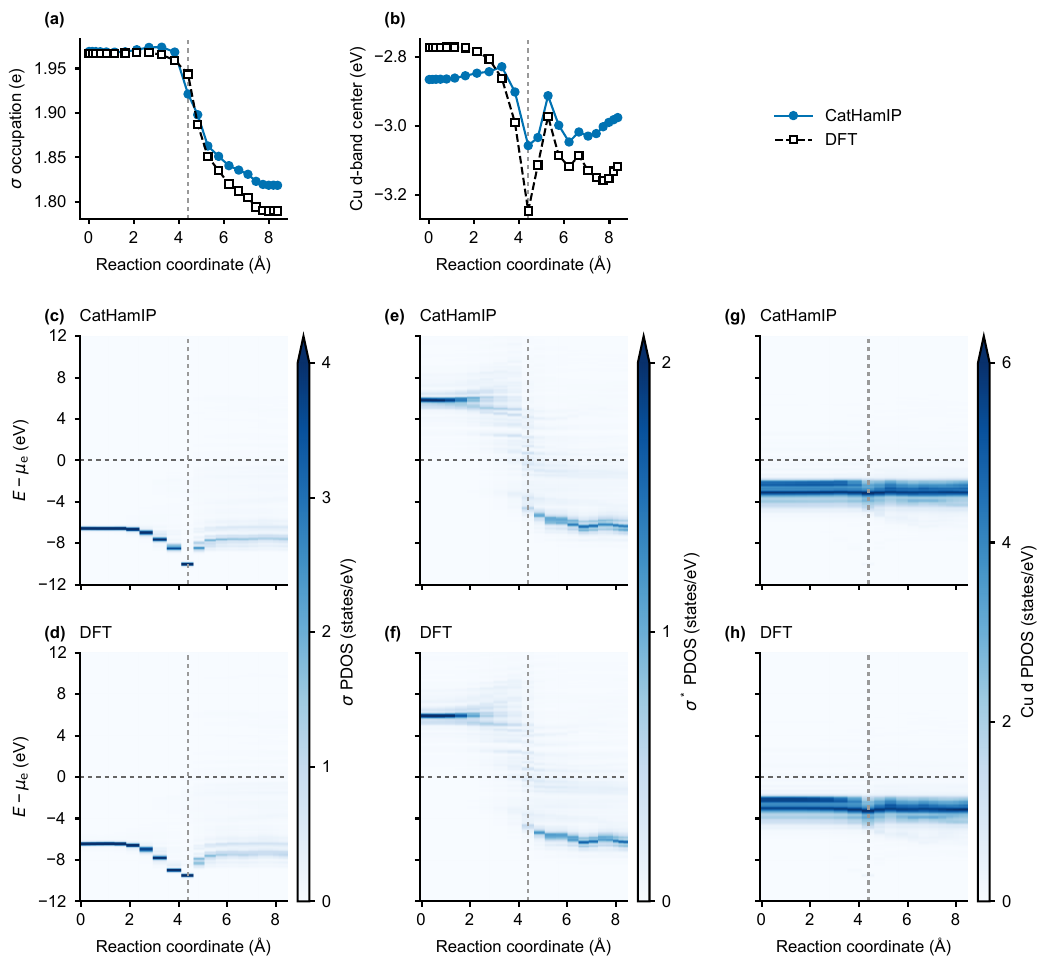}
\caption{Electronic structure along the path of the dissociative adsorption of H$_2$ on Cu(111).
(a) Occupation of the $\sigma$ orbital of H$_2$.
(b) d-band center of the outermost-layer Cu atom beneath H$_2$ in the IS (spins summed, relative to $\mu_\mathrm{e}$).
In (a) and (b), blue circles denote CatHamIP, and black open squares denote DFT single-point calculations for the same structures.
(c)--(h) PDOS projected onto the $\sigma$ (c), (d) and $\sigma^*$ (e), (f) orbitals and d PDOS of the same Cu atom as in (b) (g), (h) along the reaction coordinate.
The top row (c), (e), (g) shows CatHamIP and the bottom row (d), (f), (h) shows DFT.
The $\sigma$ and $\sigma^*$ PDOS use the same overlap-normalized projection weights as the occupations, and the Cu d PDOS uses Mulliken projection weights; all were broadened with Gaussian functions of width 0.1~eV (spins summed).
Energies are relative to the chemical potential $\mu_\mathrm{e}$, and the horizontal dashed lines mark $\mu_\mathrm{e}$.
In (a)--(h), the vertical dashed lines mark the TS.
The reaction coordinate is the same as in Fig.~\ref{M-fig:h2} of the main text.}
\label{fig:h2si}
\end{figure}

With both methods, the occupation of the bonding $\sigma$ orbital of H$_2$ stayed close to 2 up to the TS and decreased beyond it [Fig.~\ref{fig:h2si}(a) and Table~\ref{tab:8}].
With both methods, the d-band center of the Cu atom beneath H$_2$ in the IS shifted to lower energies near the TS and partly recovered after H--H bond cleavage [Fig.~\ref{fig:h2si}(b)].
The change along the path with CatHamIP followed the same trend as DFT; the CatHamIP value was about 0.1 eV lower than DFT at the IS, and its decrease at the TS was smaller than in DFT.

Figures~\ref{fig:h2si}(c)--\ref{fig:h2si}(h) show the PDOS projected onto the $\sigma$ and $\sigma^*$ orbitals and the d PDOS of the Cu atom beneath H$_2$ in the IS along the reaction coordinate.
As in the H s-orbital PDOS [Figs.~\ref{M-fig:h2}(d) and \ref{M-fig:h2}(e) of the main text], the $\sigma$ level shifted to lower energies toward the TS [Figs.~\ref{fig:h2si}(c) and \ref{fig:h2si}(d)].
The $\sigma^*$ level was above $\mu_\mathrm{e}$ and nearly unoccupied at the IS; it shifted to lower energies as H$_2$ approached the surface and appeared below $\mu_\mathrm{e}$ at the TS [Figs.~\ref{fig:h2si}(e) and \ref{fig:h2si}(f)].
This corresponds to the increase in the $\sigma^*$ occupation near the TS [Fig.~\ref{M-fig:h2}(c) of the main text].
At the FS, both the $\sigma$ and $\sigma^*$ levels lie below $\mu_\mathrm{e}$, which can be understood in terms of the broken H--H bond (Table~\ref{tab:8}).
With both methods, the Cu d PDOS remained about 1.7--4.5~eV below $\mu_\mathrm{e}$ along the whole path, and its lower edge extended slightly to lower energies near the TS [Figs.~\ref{fig:h2si}(g) and \ref{fig:h2si}(h)].

\FloatBarrier

\section{MD simulations of O on \nc{Co(0001)} and comparison with DFT}
\label{sec:s9}

This section gives details of the MD simulations in Sec.~\ref{M-sec:mdres} of the main text and compares CatHamIP predictions with DFT for the same structures.

\subsection*{Simulation conditions and structures}

Section~\ref{M-sec:md} of the main text gives the simulation conditions.
The mean kinetic temperatures of the unconstrained atoms over the 10 ps runs, averaged over the 4 trajectories, were 313 K for the clean surface and 303 K for the O-covered surface.
O remained bonded to 3 Co atoms in every trajectory and never stayed at another site for 100 fs or longer.
The nearest Co--O distance ranged from 1.68 to 1.97 \AA{}.

\subsection*{Comparison with DFT}

We compared single-point DFT and CatHamIP results at the same coordinates for 8 structures: the 0 K structure and 6 structures from the 300 K trajectories of the O-covered surface, and 1 structure from the 300 K trajectories of the clean surface.
The 300 K structures of the O-covered surface were divided into three groups by the shortest Co--O distance, and two structures were selected from each group.
DFT magnetic moments are SCF Mulliken moments, and CatHamIP moments are model predictions.
For both, exchange splittings were obtained on the same $6\times6\times1$ $k$-point mesh in the reduced basis.

\begin{figure}[htbp]
\centering
\includegraphics[width=\textwidth]{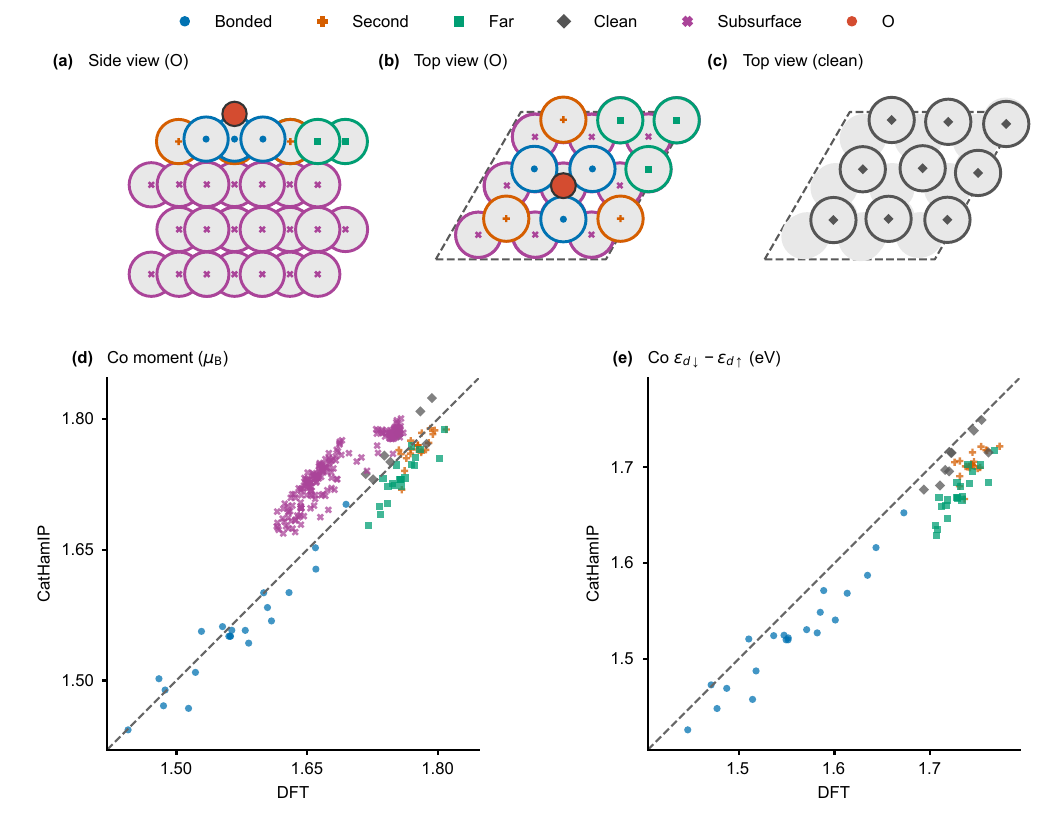}
\caption{Atom-resolved comparison for the 8 structures evaluated with DFT.
(a)--(c) Example structures.
Side (a) and top (b) views of the O-covered 0 K structure ($3\times3$ cell, 4 Co layers) and (c) top view of the clean surface.
Co outline colors and the symbols at the atom centers denote groups comprising outermost-layer Co bonded to O (Bonded), next-shell Co (Second), Co far from O (Far), outermost-layer Co on the clean surface (Clean), and Co below the outermost layer (Subsurface).
Red denotes O, and dashed lines mark the cell boundaries.
DFT (horizontal) and CatHamIP (vertical) values are given for (d) all Co magnetic moments (288 in total over the 8 structures) and (e) outermost-layer Co exchange splittings (72 in total).
Symbol colors and shapes denote the groups in (a)--(c).}
\label{fig:5}
\end{figure}

Over all Co atoms of the 8 structures combined (288 in total), the magnetic moment MAE was 0.046 $\mu_\mathrm{B}$ [Fig.~\ref{fig:5}(d)].
For outermost-layer Co (72 in total), the MAEs were 0.019 $\mu_\mathrm{B}$ for magnetic moment and 0.040 eV for exchange splitting [Figs.~\ref{fig:5}(d) and \ref{fig:5}(e)].
For Co below the outermost layer (216 in total), CatHamIP moments were on average 0.06 $\mu_\mathrm{B}$ larger than those from DFT.

\begin{figure}[htbp]
\centering
\includegraphics[width=\textwidth]{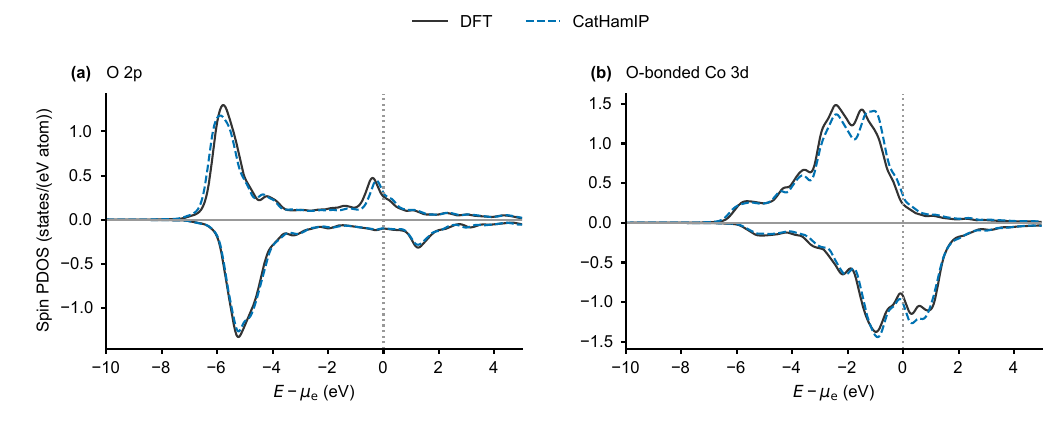}
\caption{Spin-resolved PDOS for the 300 K structures (mean over 6 structures).
(a) O 2p on the O-covered surface and (b) 3d of O-bonded Co on that surface.
Black solid lines denote DFT and blue dashed lines denote CatHamIP.
Spin-up is plotted positive and spin-down negative.
Energies are relative to the chemical potential $\mu_\mathrm{e}$ of each structure and method (dotted line), and values are per atom.}
\label{fig:6}
\end{figure}

\begin{figure}[htbp]
\centering
\includegraphics[width=\textwidth]{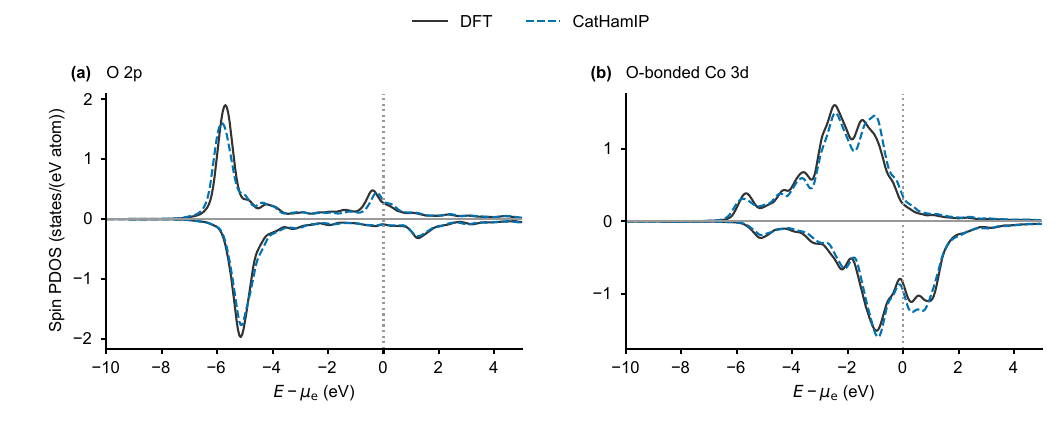}
\caption{Spin-resolved PDOS for the relaxed 0 K structure of the O-covered surface.
(a) O 2p and (b) 3d of O-bonded Co.
Black solid lines denote DFT and blue dashed lines denote CatHamIP.
Spin-up is plotted positive and spin-down negative.
Energies are relative to the chemical potential $\mu_\mathrm{e}$ of each method (dotted line), and values are per atom.}
\label{fig:7}
\end{figure}

We compared the spin-resolved PDOS of O 2p and of the 3d orbitals of O-bonded Co on identical structures (Figs.~\ref{fig:6} and \ref{fig:7}).
Averaged over the 6 structures at 300 K, the most intense O 2p peak relative to $\mu_\mathrm{e}$ was at $-5.80$ eV with DFT and $-5.90$ eV with CatHamIP for spin-up, and at $-5.25$ eV with both methods for spin-down.

\subsection*{Co--O distance and local magnetism}

For the 200 O-covered structures at 300 K, CatHamIP gave mean magnetic moments and exchange splittings of 1.56 $\mu_\mathrm{B}$ and 1.53 eV for O-bonded Co, 1.73 $\mu_\mathrm{B}$ and 1.67 eV for Co far from O (Far), and 1.77 $\mu_\mathrm{B}$ and 1.71 eV for the outermost layer of the clean surface.
Across the 600 values for O-bonded Co, the Pearson correlation coefficients with the Co--O distance were 0.86 for exchange splitting [Fig.~\ref{M-fig:6}(d) of the main text] and 0.81 for magnetic moment.

We compared the changes in local magnetism with DFT as the mean differences between bonded Co and either Co far from O or outermost-layer Co on the clean surface [Table~\ref{tab:8a}].
For the 6 O-covered structures at 300 K, the CatHamIP differences relative to Co far from O were 93\% of the DFT differences for magnetic moment and 84\% for exchange splitting; relative to outermost-layer Co on the clean surface, they were 115\% and 107\%, respectively.

\begin{table}[htbp]
\centering\small
\setlength{\tabcolsep}{3pt}
\renewcommand{\arraystretch}{1.15}
\renewcommand{\thetable}{S9(a)}
\caption{Differences between bonded Co and either Co far from O or outermost-layer Co on the clean surface.
Differences between group means were taken for each structure; the 300 K values are averaged over 6 structures, and the 0 K values are for 1 structure.}
\label{tab:8a}
\begin{tabular}{@{}l l l c c@{}}
\toprule
\textbf{Structures} & \textbf{Reference} & \textbf{Method} & \textbf{\shortstack{Magnetic moment\\difference ($\mu_\mathrm{B}$)}} & \textbf{\shortstack{Exchange splitting\\difference (eV)}} \\
\midrule
300 K & Co far from O & DFT & $-0.192$ & $-0.173$ \\
 & & CatHamIP & $-0.178$ & $-0.145$ \\
300 K & Clean outermost layer & DFT & $-0.188$ & $-0.171$ \\
 & & CatHamIP & $-0.216$ & $-0.183$ \\
0 K & Co far from O & DFT & $-0.196$ & $-0.177$ \\
 & & CatHamIP & $-0.180$ & $-0.147$ \\
\bottomrule
\end{tabular}
\end{table}

For the 18 pairs of bonded Co and O in the 300 K structures, we fitted slopes with respect to distance [Table~\ref{tab:8b} and Fig.~\ref{M-fig:6}(d) of the main text].
With both DFT and CatHamIP, shorter distances gave smaller magnetic moments and exchange splittings, and the CatHamIP slopes were 90\% (magnetic moment) and 88\% (exchange splitting) of the DFT slopes.
In a leave-one-structure-out analysis, the DFT slopes were all positive, at +0.85 to +0.98 $\mu_\mathrm{B}$/\AA{} for magnetic moment and +0.82 to +0.91 eV/\AA{} for exchange splitting.

\begin{table}[htbp]
\centering\small
\setlength{\tabcolsep}{3pt}
\renewcommand{\arraystretch}{1.15}
\renewcommand{\thetable}{S9(b)}
\caption{Slopes and correlation coefficients with respect to Co--O distance for bonded Co in the 6 structures at 300 K (18 pairs).}
\label{tab:8b}
\begin{tabular}{@{}l c c c c@{}}
\toprule
\textbf{Method} & \textbf{\shortstack{Magnetic moment\\slope ($\mu_\mathrm{B}$/\AA{})}} & \textbf{\shortstack{Correlation\\coefficient}} & \textbf{\shortstack{Exchange splitting\\slope (eV/\AA{})}} & \textbf{\shortstack{Correlation\\coefficient}} \\
\midrule
DFT & $+0.924$ & 0.88 & $+0.871$ & 0.91 \\
CatHamIP & $+0.835$ & 0.83 & $+0.766$ & 0.86 \\
\bottomrule
\end{tabular}
\end{table}

The d-band centers of bonded Co were 0.10--0.13 eV higher with CatHamIP than with DFT [Table~\ref{tab:8c}].
The exchange-splitting slope was smaller than in DFT mainly because the slope of the spin-up d-band center was overestimated; the spin-down slope was close to that in DFT.

\begin{table}[htbp]
\centering\small
\setlength{\tabcolsep}{3pt}
\renewcommand{\arraystretch}{1.15}
\renewcommand{\thetable}{S9(c)}
\caption{Spin-resolved d-band centers of bonded Co, relative to each method's chemical potential $\mu_\mathrm{e}$, and their slopes with respect to Co--O distance in the 6 structures at 300 K.}
\label{tab:8c}
\begin{tabular}{@{}l l c c@{}}
\toprule
\textbf{Spin} & \textbf{Method} & \textbf{\shortstack{d-band center\\(eV)}} & \textbf{\shortstack{Slope with\\distance (eV/\AA{})}} \\
\midrule
Spin-up & DFT & $-2.231$ & $+0.037$ \\
 & CatHamIP & $-2.103$ & $+0.182$ \\
Spin-down & DFT & $-0.676$ & $+0.908$ \\
 & CatHamIP & $-0.577$ & $+0.948$ \\
\bottomrule
\end{tabular}
\end{table}

O adsorption decreased the summed magnetic moment of the 9 outermost-layer Co atoms by 0.49 $\mu_\mathrm{B}$ with DFT and 0.78 $\mu_\mathrm{B}$ with CatHamIP (per O atom, mean over 6 structures at 300 K), an overestimate by a factor of approximately 1.6.
The difference between the methods originates mainly from Co atoms not bonded to O.
Averaged over the 300 K structures, the moments of these atoms are 1.758--1.777 $\mu_\mathrm{B}$ with DFT, comparable to or slightly larger than those on the clean surface (1.755 $\mu_\mathrm{B}$), but 1.733--1.766 $\mu_\mathrm{B}$ with CatHamIP, smaller than those on the clean surface (1.772 $\mu_\mathrm{B}$).

\subsection*{Scope of interpretation}

Because CatHamIP obtains the exchange splitting from a Hamiltonian matrix constructed from the predicted magnetic moments, the magnetic moments and exchange splittings are not independent tests.
With magnetic moments obtained from the Hamiltonian and overlap matrices, the difference between bonded Co and Co far from O in the 300 K structures was $-0.188$ $\mu_\mathrm{B}$ with DFT and $-0.133$ $\mu_\mathrm{B}$ with CatHamIP, 71\% of the DFT value.
With both methods, next-shell Co atoms (Second) have larger magnetic moments than Co far from O, and the model cannot quantify the magnetization change of the whole surface.
The values in Fig.~\ref{M-fig:6} of the main text describe the static electronic structure for the atomic configuration at each time and do not represent spin dynamics or electronic excitations.
The 600 atom--time pairs come from 4 trajectories and are not independent samples.

\clearpage

\section{Definitions of the \nc{d}-band centers}
\label{sec:s10}

Table~\ref{tab:9} summarizes the target atoms and settings of the d-band centers in each figure and table.
In all cases, the d-band center is the energy centroid weighted by the Mulliken projection onto d orbitals.

\begin{table}[htbp]
\centering\small
\setlength{\tabcolsep}{3pt}
\renewcommand{\arraystretch}{1.15}
\renewcommand{\thetable}{S10}
\caption{Target atoms and settings of the d-band centers in each figure and table. Figure numbers without S refer to the main text.}
\label{tab:9}
\begin{tabular}{@{}p{.13\linewidth}p{.16\linewidth}p{.11\linewidth}p{.20\linewidth}p{.16\linewidth}p{.10\linewidth}@{}}
\toprule
\textbf{Figure or table} & \textbf{Target atoms} & \textbf{Surface} & \textbf{Aggregation} & \textbf{Energy range (relative to the chemical potential)} & \textbf{$k$-point mesh} \\
\midrule
Figs.~\ref{M-fig:3}(b) and \ref{M-fig:3}(c) (test set) & All metal atoms in the outermost layer & Adsorbed and clean & Centroid of the summed d PDOS of all atoms [spins summed in Fig.~\ref{M-fig:3}(b); spin-resolved in Fig.~\ref{M-fig:3}(c)] & $-10$ to $+5$ eV & Same as the DFT SCF \\
Table~\ref{tab:5c} (test set) & All metal atoms in the top two layers or in all layers & Adsorbed and clean & Centroid of the summed d PDOS of all atoms (spins summed) & $-10$ to $+5$ eV & Same as the DFT SCF \\
Figs.~\ref{M-fig:4}(e) and \ref{M-fig:4}(f) (external datasets) & Metal atoms of the adsorption site (within 1.25 times the sum of covalent radii from the binding atom) & Adsorbed & Centroid of the summed d PDOS of the site atoms (spins summed) & $-10$ to $+5$ eV & Same as the DFT SCF \\
Fig.~\ref{M-fig:5} (data of Andersen \textit{et~al.}) & Metal atoms of the adsorption site & Clean & Atom-resolved centers averaged over the site atoms & Original definition (tetrahedron method; up to where the PDOS divided by the atomic volume falls below 0.01~\AA$^{-3}$/eV on the unoccupied side). Set in this work: from $-10$~eV; atomic volume $d_\mathrm{NN}^3/\sqrt{2}$, with $d_\mathrm{NN}$ the fcc nearest-neighbor distance of the original work & $14\times14$ ($14\times21$ for AB alloys) \\
Fig.~\ref{fig:h2si}(b) (reaction path) & Outermost-layer Cu atom beneath H$_2$ in the IS & Each image along the path & Spins summed & $-10$ to $+5$ eV & $5\times5\times1$ \\
Fig.~\ref{M-fig:6} (MD) & Each outermost-layer Co atom & O-covered and clean & Atom-resolved and spin-resolved & $-10$ to $+5$ eV & $6\times6\times1$ \\
\bottomrule
\end{tabular}
\end{table}

\FloatBarrier

\bibliography{references}